\UseRawInputEncoding
\documentclass[aps, pra,reprint, showpacs,nofootinbib,
superscriptaddress,10pt,floatfix,longbibliography]{revtex4-2}
\usepackage{amsmath, amssymb, braket, mathtools, amsthm}
\usepackage[qm]{qcircuit}
\usepackage{graphicx}
\usepackage{ragged2e}
\usepackage[ruled,vlined]{algorithm2e}
\usepackage{bm}
\usepackage[normalem]{ulem}
\usepackage{physics}
\usepackage[colorlinks=true, citecolor=blue, urlcolor=blue]{hyperref}  
\usepackage{orcidlink}
\usepackage[caption=false]{subfig} 
\usepackage{xcolor}     
\usepackage{microtype}         % helps overall line breaking
\usepackage{natbib}
\usepackage{ulem}
\usepackage{soul}
\usepackage{etoolbox}    
\usepackage{algpseudocode}
\usepackage{tikz}
\usetikzlibrary{arrows.meta, positioning, fit, backgrounds}

\AtBeginEnvironment{thebibliography}{%
  \sloppy
  \setlength\emergencystretch{1em}%
}
\AtEndEnvironment{thebibliography}{\fussy}

\allowdisplaybreaks
\SetKw{KwStep}{step}
\definecolor{deepGreen}{HTML}{057a20}
\definecolor{rkrPurple}{HTML}{73024F}
\definecolor{rkrblue}{HTML}{13b2ba}

\newtheorem{theorem}{\bf Theorem}

\newtheorem{definition}{\bf Definition}

\newtheorem{remark}[theorem]{\bf Remark}

\def\bmatrix#1{\left[ \begin{matrix} #1 \end{matrix} \right]}

\begin{document}

\raggedbottom

\preprint{APS/123-QED}

\title{}
\author{Neha Bag}
\email{nbag0604@gmail.com}
\affiliation{Department of Mathematics, Presidency University, Kolkata 700073, India}

\author{Rohit Sarma Sarkar}
\email{rohit15sarkar@yahoo.com(Corresponding Author)} % replace with actual email
\affiliation{Universitat Politècnica de Catalunya, Barcelona 08034, Spain}

\author{Avishek Adhikari}
\email{avishek.adh@gmail.com}
\affiliation{Department of Mathematics, Presidency University, Kolkata 700073, India}

% ----------------- Authors -----------------

% ----------------- Title -----------------
\title{A Permutation-Aware Deterministic Quantum Key Distribution Protocol in High-Dimensional Multi-Qudit Systems}

% ----------------- Abstract -----------------%

\begin{abstract}

\noindent

We introduce a novel QKD protocol in which information is encoded in the permutation structure of multi-qudit states rather than in individual subsystems. The protocol encodes secret information via permutation embedded in the ordering structure of \(n\)-qudit systems drawn from a subset of distinct-tuples, enabling intrinsic eavesdropping detection and key generation within the same measurement phase without auxiliary control modes. An explicit circuit-level realization is incorporated, wherein Bob encodes his message through a permutation unitary implemented via qudit SWAP gates, while Alice and Bob apply Haar-random unitaries to symmetrize the state space and conceal structural information. Security is analyzed under a symmetric universal quantum cloning attack model, with adversarial information bounded via Haar-averaged analysis and the Devetak--Winter rate. The protocol deterministically generates $\log_2(n!)$ secret bits per successful round, eliminating basis sifting and reducing classical post-processing requirements. Our results demonstrate that permutation-based encoding, combined with Haar-randomization and circuit-level implementability, unifies key generation and security verification at a structural level, providing a scalable and efficient framework for high-dimensional QKD with improved resilience against cloning and man-in-the-middle attacks.

\end{abstract}

\maketitle

\section{Introduction}
Quantum key distribution (QKD) enables the establishment of cryptographic keys with information-theoretic security guaranteed by the principles of quantum mechanics. Since the introduction of the BB84 protocol~\cite{BB84}, a broad class of QKD schemes has been developed, spanning prepare-and-measure protocols, entanglement-based approaches, and high-dimensional generalizations~\cite{ekert1991,scarani2009,Hu2024}. These developments have significantly improved robustness against noise, extended communication distances, and enabled experimental realizations across diverse physical platforms.

Most widely studied QKD protocols fall under the category of one-way schemes~\cite{Sulimany2025,Zhang2025GlobalQKD,Kumar2025QKDReview,Tapsin2026}, where quantum states are prepared by one party and measured by the other. In high-dimensional implementations~\cite{Zahidy2024}, such protocols offer several notable advantages, including increased information capacity per quantum carrier, improved tolerance to noise, and enhanced robustness against certain classes of eavesdropping attacks due to the enlarged Hilbert space. These features make high-dimensional QKD a promising approach for achieving higher key rates and stronger security guarantees.

However, despite these benefits, one-way protocols remain inherently probabilistic. A fundamental limitation arises from basis mismatch, wherein incompatible measurement choices between communicating parties lead to the rejection of a substantial fraction of transmitted signals during the sifting stage~\cite{scarani2009}. This inefficiency is further amplified in high-dimensional settings, where multiple mutually unbiased bases are required to ensure security~\cite{PhysRevA.101.032340}. Consequently, the advantages of higher dimensionality are often offset by increased reconciliation overhead and reduced effective key rates in practical implementations. Also the basis reconciliation step in conventional one-way QKD protocols provides the information required for a successful photon-number-splitting (PNS) attack \cite{Lutkenhaus2002}. To address these limitations, two-way QKD protocols have been proposed~\cite{Bostrom2002}, in which quantum systems traverse the communication channel twice. In such schemes, a sender prepares a quantum state, the receiver encodes information onto it, and the modified state is returned for decoding~\cite{Bostrom2002}. Protocols of this type, including deterministic schemes such as LM05~\cite{LM05}, aim to eliminate basis mismatch and enable direct key encoding. These types of protocols generally outperform one-way QKD schemes in many aspects~\cite{9174522}. Recent extensions to high-dimensional two-way QKD~\cite{article} further exploit the larger Hilbert space of qudit systems to enhance information capacity per transmission and improve resilience to noise and certain classes of attacks. By encoding information in higher-dimensional states, these protocols can, in principle, achieve higher key rates and increased robustness compared to their qubit-based counterparts. However, despite these advantages, existing two-way protocols both qubit and high-dimensional, typically rely on encoding information in individual subsystems and require explicit switching between message and control modes to detect eavesdropping~\cite{Bostrom2002}. This structural reliance introduces operational overhead and limits the extent to which the potential benefits of high-dimensional encoding can be fully realized. This operational structure introduces several challenges. First, the alternation between modes reduces efficiency and complicates implementation. Second, security is intrinsically probabilistic, as eavesdropping detection relies on statistical sampling rather than structural properties of the encoding. Third, two-way communication opens additional attack surfaces, including quantum man-in-the-middle (QMITM) attacks~\cite{Pavicic2021}, where an adversary can intercept the forward transmission, manipulate the quantum states, and resend forged systems during the backward transmission without being deterministically detected. Consequently, while two-way protocols offer a pathway toward deterministic key generation, existing designs do not fully resolve the trade-off between efficiency, security, and scalability.

These limitations motivate the exploration of alternative encoding paradigms beyond single-system representations, particularly in high-dimensional quantum systems where more expressive algebraic and combinatorial structures can be systematically exploited. In the following, we detail the underlying motivation and summarize the key contributions of this work.

\section{Motivation and Contribution}

The central limitation of existing QKD protocols both one-way and two-way lies in their reliance on encoding information within individual quantum subsystems, combined with probabilistic security verification mechanisms. In one-way protocols, inefficiencies and practical attacks arise from basis mismatch and sifting, while in two-way protocols, they are fundamentally due to the need for mode switching and statistical eavesdropping detection. In both cases, security is not an intrinsic property of the encoding itself but is instead enforced through auxiliary procedures.

This observation suggests a fundamental question:
\textit{``Can key generation and eavesdropping detection be unified within a single structural framework, eliminating the need for probabilistic verification and reconciliation overhead?"}

To give an affirmative answer of this question, in this work, we propose a shift from encoding information in individual subsystems to encoding it in the relational structure of an $n$-qudit system. Information is encoded as a permutation that lies in the ordering of distinct basis elements drawn from a combinatorial subset in which each computational basis tuple consists of mutually distinct symbols. The secret key, embedded as a permutation of these subsystems, effectively exploits the structure of the symmetric group $S_n$. This design ensures that any nontrivial disturbance to even a single subsystem almost surely maps the state outside encoding subset, enabling a unified mechanism for both key generation and eavesdropping detection through a single projective measurement, without requiring separate control modes unlike~\cite{Bostrom2002,LM05}. A central consequence of this construction is the elimination of basis sifting entirely. Every successful transmission round deterministically yields $\log_2(n!)$ bits of secret key. Furthermore, permutations can be efficiently mapped to binary strings via Lehmer coding and factoradic representation~\cite{Laisant1888,Diallo2020PermutationLV}, making the output directly compatible with classical cryptographic systems or with the Quantum Permutation Pad~\cite{Kuang_2020}. The security of the protocol arises from a combination of symmetry and operational asymmetry. Security is further reinforced by a delayed disclosure mechanism, in which Bob applies a hidden unitary operation that is revealed only after Alice confirms receipt of the quantum state. This temporal ordering introduces a structural constraint for adversarial strategies: any QMITM attack must commit to a forged backward state without the knowledge of hidden unitary, inevitably producing a state that falls outside the valid subset and is therefore detectable. Also the effectiveness of the conventional photon-number-splitting (PNS) attack \cite{Lutkenhaus2002} relies crucially on the public announcement of the preparation basis. In standard BB84, Eve performs a quantum non-demolition (QND) measurement to identify multi-photon pulses, stores one photon, and forwards the remaining photons to Bob. After Alice and Bob publicly reveal their preparation and measurement bases during the classical post-processing stage, Eve measures the stored photon in the correct basis and deterministically recovers the corresponding key bit without introducing detectable errors. In contrast, in our protocol, the preparation basis is never disclosed and thus, Eve cannot determine the correct measurement basis for her stored photon. Although photon splitting itself remains physically possible, the stored photon does not provide deterministic key information, and any attempt to measure it is fundamentally limited by the non-orthogonality of the quantum states. Therefore, the absence of basis announcement effectively removes the principal advantage of the standard PNS attack, forcing Eve to resort to more general basis-independent attacks, such as universal quantum cloning or coherent attacks.
We analyze the protocol’s security by modeling an adversary’s optimal strategy as a symmetric $1 \rightarrow 2$ universal quantum cloning machine (UQCM)~\cite{PhysRevA.54.1844}, capturing the fundamental information-disturbance trade-off imposed by quantum mechanics. We derive an upper bound on Eve’s accessible information using Haar averaging and permutation symmetry based on her lack of knowledge about the random preparation basis, and characterize the secret key rate via the Devetak--Winter bound~\cite{Devetak_2005}.
From a physical implementation perspective, we also provide explicit qudit circuit constructions for all protocol components, including state preparation, permutation encoding via SWAP networks, and arbitrary $\mathrm{SU}(d)$ decompositions using generalized Z-Y-Z schemes~\cite{Nielsen:2012yss,2024PhRvA.110a2617S}. These constructions demonstrate that the protocol is compatible with standard qudit-based quantum architectures.
Overall, the protocol replaces subsystem-based encoding and probabilistic sifting with a symmetry-driven framework that unifies key generation and security verification. This enables deterministic key extraction, removes basis mismatch, and establishes permutation encoding as an effective primitive for high-dimensional quantum cryptography.

\newpage
The remainder of the paper is organized as follows. Sec.~\ref{Sec. 2} introduces the necessary preliminaries and notation. Sec.~\ref{section 4} describes the protocol in detail. Sec.~\ref{sectionpermutation} provides circuit constructions. Sec.~\ref{sec:qpp_integration} discusses cryptographic integration of permutation keys. Sec.~\ref{Security} presents the full security analysis, and Sec.~\ref{Conclusion} concludes with future directions.

\section{Preliminaries and Notation} \label{Sec. 2}

In this section, we go over the definitions, notations, mathematical framework and tools that are adapted and implemented in our proposed protocol and its subsequent security analysis. We provide  a list of notations in the following Table \ref{tab:notation} that are used throughout the paper. 

\begin{table*}[t]
\centering
\caption{Notation used throughout the protocol and security analysis.}
\scriptsize
\renewcommand{\arraystretch}{1.05}
\setlength{\tabcolsep}{4pt}
\begin{tabular}{|c| p{6cm} | c| p{6cm}|}
\hline
\textbf{Symbol} & \textbf{Description} & \textbf{Symbol} & \textbf{Description} \\
\hline
$d$ & Dimension of a single qudit Hilbert space 
& $U_{BE}, U_{BE'}$ & Eve's forward and backward symmetric universal cloning unitaries \\
$n$ & Number of qudits transmitted per round 
& $\rho_{BE}$ & Joint state of Bob and Eve \\
$N$ & Total number of protocol rounds 
& $\rho_{BEE'}$ & Joint state including Eve's forward and backward probes \\
$\mathcal{H}_d$ & Single-qudit Hilbert space $\mathbb{C}^d$ 
& $\bar{\rho}$ & Haar-averaged quantum state \\
$\mathcal{H}_d^{\otimes n}$ & Global Hilbert space $\bigotimes_{k=1}^n \mathcal{H}_{d,k}$ 
& $\mathcal{T}_n$ & Haar twirling channel $\int U^{\otimes n}\rho(U^\dagger)^{\otimes n} d\mu(U)$ \\
$\mathcal{E}_{n,d}$ & Set of distinct tuples $(i_1,\ldots,i_n)$ with $i_k \neq i_\ell$ 
& $d\mu(U)$ & Haar measure on $\mathrm{SU}(d)$ \\
$\mathcal{H}_{\mathcal{E}_{n,d}}$ & Set of the $n$ qudit distinct product states
& $\eta$ & Shrinking factor of the depolarizing channel \\
$\rho$ & Quantum density operator 
& $F$ & Single-qudit fidelity under cloning attack \\
$P_{\mathrm{sym}}$ & Projector onto the symmetric subspace 
& $E_\pi$ & Observable permutation error rate \\
$P_{\mathrm{asym}}$ & Projector onto the antisymmetric subspace 
& $E_{\mathrm{crit}}$ & Critical error threshold \\
$(i_1,\ldots,i_n)$ & Ordered tuple chosen by Alice 
& $p$ & Probability Eve applies the universal cloning attack per qudit \\
$S_n$ & Symmetric group of permutations on $n$ elements 
& $p_{\mathrm{crit}}$ & Critical attack probability threshold \\
$\pi$ & A permutation in $S_n$ 
& $P_{\mathrm{accept}}$ & Probability of accepting a block \\
$P_\pi$ & Unitary operator representing permutation $\pi$ 
& $\bar{\rho}^{\mathrm{fix}}_{BE}$ & Haar-averaged state for a fixed point ($\pi^{-1}(k)=k$) \\
$V_r$ & Alice's random unitary in round $r$ 
& $\bar{\rho}^{\mathrm{mov}}_{BE}$ & Haar-averaged state for a moved index ($\pi^{-1}(k)\neq k$) \\
$Q_r$ & Bob's hidden unitary applied to each qudit 
& $S$ & Fixed-point pattern of permutation $\pi$ \\
$\mathsf{F}$ & Swap operator on $\mathcal{H}_d \otimes \mathcal{H}_d$ 
& $P(S)$ & Probability distribution over fixed-point patterns \\
$L(\pi)$ & Lehmer code representation of permutation $\pi$ 
& $S(\rho)$ & Von Neumann entropy \\
$\mathrm{rank}(\pi)$ & Factoradic rank of the permutation $\pi$ 
& $\chi(\pi:E)$ & Holevo information bound on Eve's knowledge of $\pi$ \\
$\mathcal{D}_m$ & Number of derangements of $m$ elements 
& $I(B:A)$ & Mutual information between Bob and Alice \\
$K$ & Secret key rate per round 
& $\mathcal{K}$ & Final distilled secret key \\
\hline
\end{tabular}
\label{tab:notation}
\end{table*}

\subsection*{A. Hilbert Space and Encoding Strategy} \label{Sec. 2.1}

Let $\mathcal{H}_d\cong \mathbb{C}^d$ denote the Hilbert space of a single $d$-level quantum system (qudit). The Hilbert space comprising $n$ qudits is written as follows: 
\begin{equation*}
\mathcal{H}_d^{\otimes n} = \bigotimes_{k=1}^{n} \mathcal{H}_{d,k}, 
\qquad \dim(\mathcal{H}_d^{\otimes n}) = d^n.
\end{equation*}
The index $k$ in $\mathcal{H}_{d,k}$ labels the position of the qudit, indicating that the corresponding subsystem is the qudit located at the $k$-th position.

Our proposed protocol restricts state preparation to cases where all local levels or qudit states are distinct. In other words, the state, for example say $
\ket{00}$, for a $2$-qubit system, is not allowed. This constraint ensures that permutations act injectively on the encoding set, enabling unambiguous decoding. Now, we consider the following definition.

\begin{definition}[Encoding Set] 
The set of distinct $(n \leq d)$-tuples, denoted by
\begin{eqnarray}\label{Eq. 2}
\mathcal{E}_{n,d} = \{(i_1,\dots,i_n) : i_k \in \{0,\dots,d-1\},\\ \nonumber\; i_k \neq i_\ell \text{ for } k \neq \ell \}.
\end{eqnarray} is considered to be the encoding set for this protocol. Its cardinality is
\begin{equation*}
|\mathcal{E}_{n,d}| = \frac{d!}{(d-n)!}.
\end{equation*}
\end{definition}

The corresponding set of qudit states that are used for encoding computational basis is,
\begin{equation*}
\mathcal{H}_{\mathcal{E}_{n,d}} = \{\, |i_1 \cdots i_n\rangle : (i_1,\dots,i_n) \in \mathcal{E}_{n,d} \,\}.
\end{equation*}

\subsection*{B. Symmetric Structure and Schur--Weyl Duality} \label{Sec. 2.2}

Let $\pi \in S_n$ be a permutation of $n$-distinct elements. Suppose we have an $n$-tuple $(i_1,i_2,\hdots,i_n)$. Then \begin{eqnarray*} 
&&\pi:\mathcal{E}_{n,d}\rightarrow \mathcal{E}_{n,d}\\
   \implies &&  \pi(i_1,i_2,\hdots,i_n)= (i_{\pi^{-1}(1)}\dots i_{\pi^{-1}(n)}).
\end{eqnarray*} 

In order to incorporate this symbolic permutation in our quantum circuit, we define the group of permutation matrix $\mathcal{S} = \{P_\pi : \pi \in S_n\} \subset M_{d^n}(\mathbb{R})$ ($d^n\times d^n$ real matrix) such that $P_\pi\in \mathcal{S}$ defines an action $\circ$ on the set $\mathcal{H}_{\mathcal{E}_{n,d}}$ where the action $\circ:\mathcal{S} \times \mathcal{H}_{\mathcal{E}_{n,d}}\rightarrow \mathcal{H}_{\mathcal{E}_{n,d}}$ is acted as,

\begin{eqnarray*}
    \circ(P_\pi,|i_1\cdots i_n\rangle) =  |i_{\pi^{-1}(1)}\cdots i_{\pi^{-1}(n)}\rangle
\end{eqnarray*}

%In this paper, $\pi$ acts as a symbolic permutation on the states that changes a state to another state such that the qudits are permuted. For example, 

%For each permutation $\pi \in S_n$, define the unitary operator
%\begin{equation}
%P_\pi |i_1\dots i_n\rangle = |i_{\pi^{-1}(1)}\dots i_{\pi^{-1}(n)}\rangle.
%\end{equation}

$\mathrm{SU}(d)$, being the group of unitary matrices with determinant one and dimension $d\times d$, we define the set of collective unitaries
\begin{equation*}
\mathcal{U} = \{ U^{\otimes n} : U \in \mathrm{SU}(d) \}.
\end{equation*} Then the following result holds.

\noindent\textbf{Result:}~[Schur--Weyl Duality]\label{Result} 
\cite{PRXQuantum.2.010201} The actions of $\mathcal{U}$ and $\mathcal{S} = \{P_\pi : \pi \in S_n\}$ on $\mathcal{H}_d^{\otimes n}$ are mutual commutants. In particular,
\begin{eqnarray} \label{Schur weyl duality}
\mathrm{Comm}(\mathcal{U}) = \mathrm{span}\{P_\pi : \pi \in S_n\}.
\end{eqnarray}
This result plays a crucial role in encoding the permutation $\pi$ in our protocol, as will be discussed in Sec.~\ref{section 4}.\\

\subsection*{C. Symmetric Universal Quantum Cloning Machine for Qudits} \label{SUQCM}
To analyze the security of the protocol against eavesdropping attacks, it is necessary to model the optimal strategy available to an adversary, one that maximizes information gain while minimizing the induced disturbance. Symmetric universal quantum cloning machines~\cite{PhysRevA.54.1844} provide a natural framework for this purpose, as they embody the fundamental information–disturbance trade-off imposed by quantum mechanics. Although, generating a perfect clone of an unknown quantum state is impossible due to No-Cloning Theorem~\cite{Wootters1982}, such mechanisms describe a class of cloning attacks in which the eavesdropper extracts maximal information while introducing minimal and symmetric disturbance to the transmitted quantum states.\\

The $1 \rightarrow 2$ (generating two-copies from a single quantum state) symmetric universal quantum cloning machine (UQCM) for a $d$-dimensional qudit was first proposed by Bužek and Hillery~\cite{PhysRevA.54.1844}. Subsequently, Werner et al~\cite{PhysRevA.58.1827} proved the optimality of this cloning transformation for arbitrary quantum states in finite-dimensional Hilbert spaces, in the sense that it maximizes the single-clone fidelity over all symmetric and universal completely positive trace-preserving maps.
The cloning transformation applied by Eve to an input computational basis state 
$|i\rangle \in \mathbb{C}^d$ is defined as~\cite{PhysRevA.54.1844}
\begin{widetext}
\begin{equation*}
|i\rangle \otimes |0\rangle \otimes |R\rangle
\;\longrightarrow\;\
\sqrt{\frac{2}{d+1}} \, |i i\rangle \otimes |R_{ii}\rangle
+
\frac{1}{\sqrt{2(d+1)}} \sum_{j \neq i}^{d-1} 
\big( |i j\rangle + |j    i\rangle \big) \otimes |R_{j i}\rangle,
\label{eq:uqcm-transformation}
\end{equation*}
\end{widetext}
where $|0\rangle$ is the blank qudit, $|R\rangle$ is the initial ancilla state, and 
$\{|R_{ii}\rangle, |R_{ji}\rangle\}$ are orthonormal ancilla states. 
Tracing out the ancilla system yields the reduced two-qudit density matrix
\begin{eqnarray} 
\label{Reduced Density Matrix}
\frac{1}{2(d+1)} 
\Big(
2 \, |i i\rangle \langle i i|
+
|i\rangle \langle i| \otimes I
+
I \otimes |i\rangle \langle i|
\Big).
\end{eqnarray}

This map is called a \emph{symmetric universal quantum cloning map}~\cite{Fan_2014} 
because it simultaneously satisfies two key properties:

\begin{enumerate}

\item 
\textit{Universality.}
The coefficients in Eq.~\ref{Reduced Density Matrix} are independent of the 
specific input basis state $|i\rangle$. Consequently, the same structure holds 
for an arbitrary input state $|\phi\rangle \in \mathbb{C}^d$, leading to the following.
\begin{eqnarray*}
\frac{1}{2(d+1)}
\Big(
2 |\phi\phi\rangle\langle\phi\phi|
+
|\phi\rangle\langle\phi| \otimes I
+
I \otimes |\phi\rangle\langle\phi|
\Big).
\end{eqnarray*}
\item 
\textit{Symmetry.}
Both output qudits are treated identically. Tracing out either qudits from 
Eq.~\ref{Reduced Density Matrix} yields the same single-qudit reduced state, Which are called clone states defined as
\begin{eqnarray*}
\rho_\text{clone}=\frac{1}{2(d+1)}
\Big(
(d+2)\,|i\rangle\langle i|
+
I
\Big)
\end{eqnarray*}
\end{enumerate}
This ensures that neither clone is `privileged' over the other i.e. no clone has a higher fidelity with the original state than the others.

It is also known that the universal cloning map acts as a depolarizing channel~\cite{Nielsen:2012yss}. For a $d$ dimensional space, this quantum channel description for any arbitrary quantum density matrix $\rho \in \mathbb{C}^d$ is,
\begin{eqnarray*}\label{channel}
    \mathcal{E}(\rho)
=
\eta \rho + (1-\eta)\frac{I}{d},
\end{eqnarray*}

where $\eta$ is called as the shrinking factor~\cite{Fan_2014} and
\[
\eta = \frac{d+2}{2(d+1)}
\]
for a $1 \to 2$ symmetric universal quantum cloning map. \\
\textit{Fidelity of the clones:}
The quality of the clones is quantified by the \emph{fidelity} between the input state $\rho_\text{in} = | \phi \rangle \langle \phi |$ and the reduced density matrix of a clone $\rho_\text{clone}$, $$
F = \mathrm{Tr} \big[ | \phi \rangle \langle \phi | \, \rho_\text{clone} \big].$$
For the $1 \to 2$ symmetric UQCM, we know that the fidelity is \cite{PhysRevA.58.1827}
\begin{equation*}
F = \frac{d+3}{2(d+1)},
\end{equation*}
which is independent of the input state in a $d$ dimensional space, reflecting the universality of the cloning machine\cite{PhysRevA.54.1844}.

A comprehensive discussion can be found in Ref \cite{Fan_2014}. The above tools play a central role in modeling Eve's attack in both forward and backward directions in the following section \ref{Eve's attack model}.

\subsection*{D. Haar Averaging and Symmetry Reduction} \label{Sec. 2.3}
We also define the Haar measure and the Haar average, as they are used in the security analysis of the protocol.

\begin{definition}[Haar Measure and Haar average] \cite{Mele2024introductiontohaar} 
Let $\mathrm{SU}(d)$ be the group of $d \times d$ special unitary operators. The Haar measure, denoted by $\mu(U), U\in \mathrm{SU}(d)$, is the unique normalized ($\int_{\mathrm{SU}(d)} d\mu(U)=1$) measure invariant under left and right multiplication by any $V \in \mathrm{SU}(d)$. For a function $f:\mathrm{SU}(d)\to\mathbb{C}$, the Haar average is defined as
\begin{equation*}
\int_{\mathrm{SU}(d)} f(U)\, d\mu(U).
\end{equation*} 
\end{definition}
 We also define the following. 
\begin{definition}[Haar Twirling]
The Haar twirling map acting on $n$ qudits is defined by
\begin{equation*}
\mathcal{T}_n(\rho) = \int_{\mathrm{SU}(d)} U^{\otimes n} \rho (U^\dagger)^{\otimes n} \, d\mu(U),
\end{equation*} where, $\rho$ is the density operator of $n$ qudits.
\end{definition}

By construction, $\mathcal{T}_n(\rho)$ is invariant under all collective unitaries. Hence,
\begin{equation*}
\mathcal{T}_n(\rho) \in \mathrm{Comm}(\mathrm{SU}(d)),
\end{equation*}
and by Schur--Weyl duality, from Eq.~\ref{Schur weyl duality} we can write,
\begin{equation*}
\mathcal{T}_n(\rho) \in \mathrm{span}\{P_\pi : \pi \in S_n\}.
\end{equation*}
We use Haar average and twirling to mathematically model Eve's lack of knowledge about Alice's secret and random preparation basis.
\medskip

For {single-qudit case i.e. when $n=1$}, $\mathcal{T}_1(\rho)$ reduces to $\mathrm{span}\{I\}$, yielding
\begin{equation}\label{haar twirl, n=1}
\mathcal{T}_1(\rho) = \frac{\mathrm{Tr}(\rho)}{d}\, I,
\end{equation}
i.e., the maximally mixed state.

%\subsection*{D. Two-Qudit Structure and Symmetry Sectors}\label{Sec. 2.4}

For $n=2$, the commutant is spanned by the identity and the swap operator. To know the simplified form of $\mathcal{T}_2(\rho)$, we require the following definitions.

\begin{definition}[Swap Operator]
The swap operator $\mathsf{F}$ is defined by
\begin{eqnarray*}
\mathsf{F}\,|i\rangle \otimes |j\rangle = |j\rangle \otimes |i\rangle.
\end{eqnarray*}
\end{definition}

The circuit of the operator $\mathsf{F}$, is discussed in Sec. \ref{sectionpermutation}.

\begin{definition}[Symmetric and Antisymmetric Subspaces]
The space $\mathcal{H}_d \otimes \mathcal{H}_d$ decomposes as
\begin{eqnarray*}
\mathcal{H}_d \otimes \mathcal{H}_d = \mathcal{H}_{\mathrm{sym}} \oplus \mathcal{H}_{\mathrm{asym}},
\end{eqnarray*}
where
\begin{align*}
\mathcal{H}_{\mathrm{sym}} &= \{ |\psi\rangle : \mathsf{F}|\psi\rangle = |\psi\rangle \}, \\
\mathcal{H}_{\mathrm{asym}} &= \{ |\psi\rangle : \mathsf{F}|\psi\rangle = -|\psi\rangle \}.
\end{align*}
\end{definition}
$\mathcal{H}_{\mathrm{sym}}$ and $\mathcal{H}_{\mathrm{asym}}$ are called symmetric and antisymmetric subspaces respectively. \\

The corresponding projectors are,
\begin{align*}
P_{\mathrm{sym}} &= \frac{I + \mathsf{F}}{2}, \\
P_{\mathrm{asym}} &= \frac{I - \mathsf{F}}{2},
\end{align*}
satisfying
\begin{eqnarray*}
P_{\mathrm{sym}} + P_{\mathrm{asym}} = I, 
\quad P_{\mathrm{sym}} P_{\mathrm{asym}} = 0.
\end{eqnarray*}

Consequently, the Haar-averaged two-qudit state takes the form
\begin{eqnarray*}
\mathcal{T}_2(\rho) = \alpha P_{\mathrm{sym}} + \beta P_{\mathrm{asym}},
\end{eqnarray*}
or equivalently,
\begin{eqnarray} \label{haar twirl,n=2}
\mathcal{T}_2(\rho) = a I + b \mathsf{F},
\end{eqnarray}
where, $a= \frac{(\alpha+\beta)}{2}$ and $b=\frac{\alpha-\beta}{2}$.\\

The subsequent section provides a precise formulation and step-by-step description of the proposed protocol.

\section{Proposed Protocol} \label{section 4} 
In this section, we describe a permutation-based quantum key distribution protocol built upon the framework introduced in Sec.~\ref{Sec. 2}. The protocol exploits permutation encoding over the distinct-tuple subset and operates using a two-way quantum communication channel together with an authenticated classical channel. We assume that state preparation and measurement devices used by the legitimate parties are trusted. As mentioned in above Sec.~\ref{Sec. 2} The protocol is implemented on the $n$-qudit Hilbert space 
\begin{equation*}
\mathcal{H}_d^{\otimes n} = \bigotimes_{k=1}^n \mathcal{H}_{d,k}, \qquad \dim(\mathcal{H}_d^{\otimes n}) = d^n.
\end{equation*}

 We also restrict the state preparation to the set of qudit states $\mathcal{H}_{\mathcal{E}_{n,d}}$ corresponding to the subset of distinct tuples ${\mathcal{E}_{n,d}}$ defined in Eq.~\ref{Eq. 2}. Such a subset $\mathcal{H_E}_{n,d}$ can be prepared by applying distinct qudit $X$-gate operations on the state $\ket{00\hdots0}$ (For further details on the quantum gates, see Sec. \ref{sectionpermutation}). 
 
%These elements span the ``distinct-tuple'' subspace of $\mathcal{H}_B$,
%$\mathcal H_{\rm dist}
 %   = \mathrm{span}\{\,|i_1\cdots i_n\rangle :(i_1,\ldots,i_n)\in \mathcal{E}_{n,d}\} \,$
%which has dimension $N_{\rm dist}=d!/(d-n)!$.
%Applying $V_r$ to each subsystem defines the secret subset,
    %$\mathcal H_{\rm dist}^{(V_r)} = (V_r^{\otimes n})\,\mathcal{E}_{n,d}\},$. This set has same cardinality as $\mathcal{E}_{n,d}$ and serves as the effective input set of states for the protocol.

The protocol proceeds over $N$ independent rounds. It is of note that, in this context, we consider a round to be defined as a complete communication cycle in the quantum channel, where Alice sends a quantum state to Bob, Bob applies an operation, and the altered state is returned to Alice. In each round $r, r\in\{1,\hdots,N\}$, the protocol is carried out in the following way:
\begin{itemize}
    \item\textbf{Preparation of Quantum States by Alice:} Alice begins the protocol by selecting an ordered tuple $(i_1,\ldots,i_n)$ from
$\mathcal{E}_{n,d}
    = \{ (i_1,\ldots,i_n) : i_k \neq i_\ell \ \text{for}\ k \neq \ell \},$
where $|\mathcal{E}_{n,d}| = d!/(d-n)!$ and the parameters $n$ and  $d$ are publicly known (here we assume $n\leq d$). Then Alice prepares the state  $\ket{i_1i_2\cdots i_n} \in\mathcal{H_E}_{n,d}$.

Subsequently, Alice chooses a randomly generated secret special unitary operator $V_r \in \mathrm{SU}(d)$.  Alice then prepares the following state:
\begin{eqnarray*}\label{Sending state}
|\Psi_{r}\rangle = \bigotimes_{k=1}^{n}V_r|i_k\rangle.
\end{eqnarray*}
    \item\textbf{Encoding by Bob:} Upon reception of the state set from Alice, Bob applies a secret permutation $\pi$ by passing the states through a qudit quantum circuit (described in Sec.~\ref{sectionpermutation}) whose unitary representation is the permutation matrix $P_\pi$. Then, he applies a hidden special unitary $Q_r \in \mathrm{SU}(d)$ to each qudit and sends the altered quantum states back to Alice. Now, it is of note that the following identity holds:
\begin{eqnarray}\label{schur} 
 (Q_r^{\otimes n} P_\pi) \bigotimes_{k=1}^{n}V_r|i_k\rangle&&=(Q_r^{\otimes n})(V^{\otimes n})P_\pi\ket{i_1i_2\cdots i_n}\nonumber\\&&=\bigotimes_{k=1}^{n}Q_r V_r|i_{\pi^{-1}(k)}\rangle.    
\end{eqnarray} The identity in Eq. \ref{schur} directly follows from the Result given in Eq.~\ref{Schur weyl duality}

The permutation encodes Bob’s secret key, while the presence of \( Q_r \) prevents a quantum man-in-the-middle (QMITM)~\cite{Pavicic2021} adversary from extracting information about the applied permutation. This mechanism is discussed in detail in the corresponding remark (see~\ref{QMITM Attack Prevention}).

\item\textbf{Announcement through classical channel:} After receiving the returned states, Alice stores the state in the quantum memory \cite{Brennen2015} and confirms publicly the reception  on a classical authenticated channel, then Bob reveals the special unitary matrix $Q_r$ publicly using a classical authenticated channel. 
\item\textbf{Measurement and decoding by Alice:} After learning about $Q_r$, Alice removes the hidden unitary by applying $Q_r^\dagger$:
\begin{eqnarray*}
    \bigotimes_{k=1}^{n}Q_r^{\dagger } (Q_r^{})V_r|i_{\pi^{-1}(k)}\rangle  
=\bigotimes_{k=1}^{n}V_r|i_{\pi^{-1}(k)}\rangle. \label{Bob's Encoding}
\end{eqnarray*}

This procedure ensures the authenticity of the quantum state.
Alice then takes her secret unitary $V_r$ and applies the following step:\begin{eqnarray*}
   \bigotimes_{k=1}^{n}V_r^\dagger V_r|i_{\pi^{-1}(k)}\rangle.
\end{eqnarray*} 
Alice now measures her state in the standard computational basis and obtains the output state $\ket{j_1\cdots j_n}$. From this state, she obtains the tuple, $(j_1,\ldots,j_n) = (i_{\pi^{-1}(1)},\ldots,i_{\pi^{-1}(n)}),$ By comparing the tuples, she deterministically reconstructs the permutation ${\pi}$. The reconstructed permutation from Alice’s measurement is then used as the key symbol.
Any unintended measurement results that do not lie in the set $\{i_{\pi^{-1}(1)}, \ldots, i_{\pi^{-1}(n)} : \pi \in S_n\}$ are considered to be Eve’s interference, and the corresponding round is discarded. This step is called ``Subset Verification". 
\end{itemize}

Now, continuing the above procedure for $N$ rounds, we proceed as follows:

\begin{figure}
    \centering
    \includegraphics[width=1.1\linewidth,height=0.39\textheight]{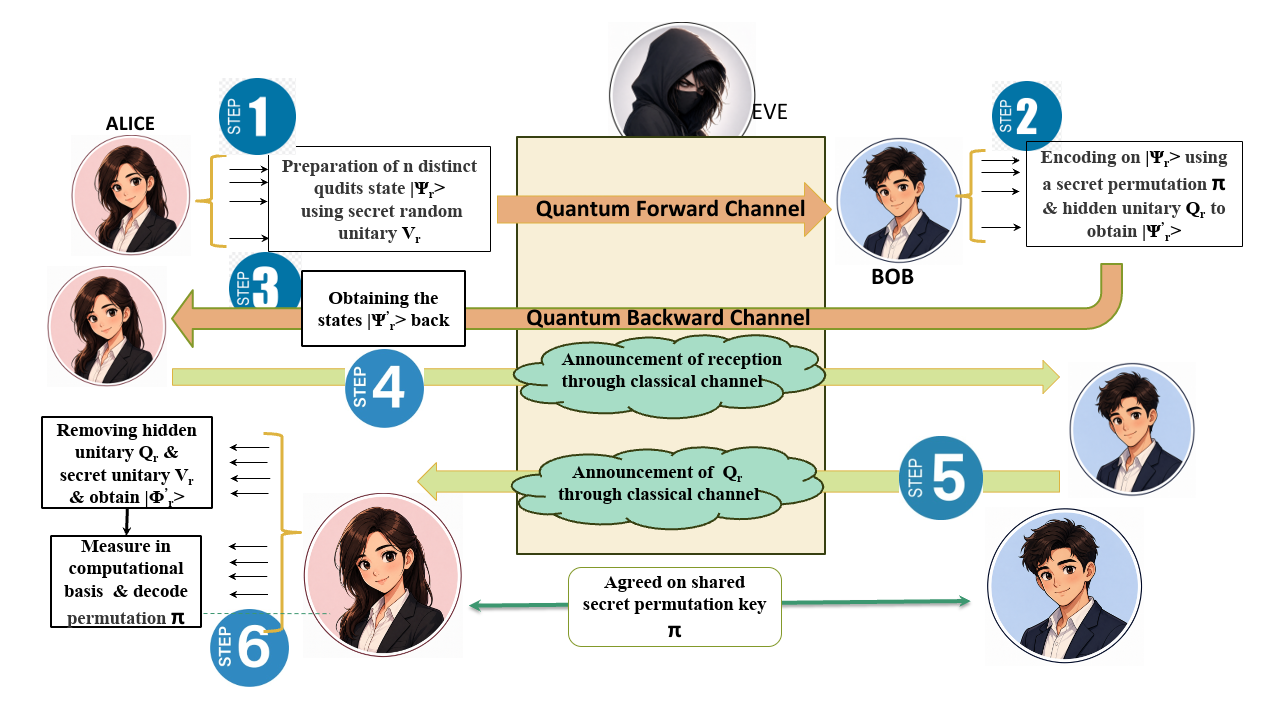}
    \caption{Pictorial representation of a successful rth round of the protocol mentioned in Algorithm \ref{alg:pqkd}}
    \label{fig:placeholder}
\end{figure}

\newpage
\begin{itemize}
    \item\textbf{Parameter Estimation:} From the selected outcomes which pass the ``Subset Verification" step, a small subset of permutation indices is revealed to verify the integrity of the   channel~\cite{PhysRevResearch.3.013274,Renner:2005qbj}. Using this revealed subset, Alice and Bob estimate the observable permutation error rate $E_\pi$ (Derive in section~\ref{Detection Probability of}), which quantifies the fraction of accepted rounds affected by permutation-preserving errors. This parameter serves as the effective noise metric of the protocol. The security is then determined by comparing the estimated error rate with a critical threshold $E_{crit}$ (discussed in section~\ref{sec:secret_key_rate}). If $E_\pi < E_{crit}$, secure key extraction is possible, whereas if $E_\pi \geq E_{crit}$, the protocol is aborted.
    \item\textbf{Classical post processing} At the end of each successful round, the pair yields a deterministic shared key of size $\log_2(n!)$ bits. As established in Sec.~\ref{sec:Canonical Ordering of Permutations}, permutations admit a canonical encoding into binary strings via the Lehmer code~\cite{Diallo2020PermutationLV} and factoradic representation~\cite{Laisant1888}. When the protocol is repeated over $N$ rounds, the full permutation key is obtained by concatenating the keys from all $k\le N$ perfect rounds, producing a shared key string of length $k \log_2(n!)$ bits. After concatenation, this sequence can be transformed into a final binary key $\mathcal{K}$ suitable for cryptographic use. 
\end{itemize}

\begin{remark} \label{QMITM Attack Prevention}
It is to be noted that an adversary, Eve may intercept Alice's forward states and use her own custom unitarily prepared qudit states and send to Bob to know the permutation key. However, she must commit to send a correctly encoded state back to Alice before learning about $Q_r$. Physically, this creates a fundamental incompatibility i.e. any forged state lacks the correct unitary operator because the permutation matrix $P_\pi$ is embedded inside $Q_r^{\otimes n}$ which is yet to be disclosed. Thus, Eve cannot reproduce Bob's action coherently. This mismatch between the forged unitary and the true unitary breaks both the permutation-encoded correlations and the distinct-tuple structure, driving the forged state outside the set $\mathcal{H_E}_{n,d}^{(V_r)}= \{V_r^{\otimes n}\ket{i_1\cdots i_n}| \ket{i_1 \cdots i_n}\in\,\mathcal{H_E}_{n,d}\}$ with high probability. Since $Q_r$ acts similarly on different registers, Eve inevitably introduces a large disturbance that Alice detects. Thus, the interplay of the hidden unitary and the ordering/timing asymmetry in unitary declaration from Bob, provide strong operational robustness against QMITM attacks. Hence, as a result of this procedure, the quantum state that is used in our protocol is authenticated.\\ 
\end{remark}

We provide an algorithmic depiction of the proposed protocol in Algorithm \ref{alg:pqkd} and a pictorial presentation of a successful round in Fig.~\ref{fig:placeholder}.

% Privacy amplification using\cite{} are then applied to the retained rounds,
%This timing structure and hidden rotation provide strong protection against quantum man-in-the-middle (QMITM) attacks.

%Alice sends each $V|i_k\rangle$ along the spatial path $p_k$%. 

%The distinct internal
%structure ensures that any disturbance will violate the global pattern, enabling immediate detection.

%Upon reception, Bob applies a secret permutation $P_\pi$ using a qudit quantum circuit. He then applies a hidden rotational unitary $Q_r \in \mathsf{SU(d)}	 $ to each qudit.
%\[
%(Q_r^{\otimes n} P_\pi) \bigotimes_{k=1}^{n}V_r|i_k\rangle=\bigotimes_{k=1}^{n}Q_r V_r|i_{\pi^{-1}(k)}\rangle.
%\]

\begin{algorithm}[H]
\caption{Permutation-Based Two-Way Quantum Key Distribution Protocol}
\label{alg:pqkd}

\KwIn{Integers $n,d$ with $n \le d$, number of rounds $N$}
\KwOut{Shared secret key $\mathcal{K}$}

\textbf{Provided:} Two-way quantum channel, authenticated classical channel, distinct-tuple set 
$\mathcal{E}_{n,d}$, and symmetric group $S_n$. \\

\For{$r \gets 1$ \KwTo $N$}{
    \textbf{Quantum Communication Phase:}
    \textbf{(Preparation by Alice):}
    \begin{itemize}
        \item Sample $(i_1,\ldots,i_n) \in \mathcal{E}_{n,d}$ and choose $V_r \in \mathrm{SU}(d)$.
        \item Prepare $\ket{\Psi_r} = \bigotimes_{k=1}^n V_r \ket{i_k}$ and send to Bob.
    \end{itemize}
    \textbf{(Encoding by Bob):}
    \begin{itemize}
        \item Choose $\pi \in S_n$ with operator $P_{\pi}$ and $Q_r \in \mathrm{SU}(d)$.
        \item Apply on $\ket{\Psi_r}$ and get $\ket{\Psi'_r}=(Q_r^{\otimes n} P_{\pi}) \ket{\Psi_r}$ which he sends back to Alice.
    \end{itemize}
    \textbf{Classical Communication Phase:} 
    \begin{itemize}
        \item After Alice obtains back the states from Bob and stores in quantum memory, she announces her reception of states in a classical authenticated channel. 
        \item Then, Bob announces $Q_r$ also through a classical authenticated channel. 
    \end{itemize}
    \textbf{Quantum Measurement Phase:}
    \textbf{(Decoding and Measurement by Alice):}
    \begin{itemize}
        \item Apply 
        $\ket{\Phi_r} = (V_r^\dagger Q_r^\dagger)^{\otimes n} \ket{\Psi'_r}$.
        \item Measure in computational basis to obtain $(j_1,\ldots,j_n)$.
    \end{itemize}
    \textbf{(Permutation Recovery and Subset Verification by Alice):}
    \begin{itemize}
        \item \textbf{If} $(j_1,\ldots,j_n)$ is a permutation of $(i_1,\ldots,i_n)$:
        \begin{itemize}
            \item Determine $\pi$ such that 
            $(j_1,\ldots,j_n) = (i_{\pi^{-1}(1)},\ldots,i_{\pi^{-1}(n)})$.
            \item Store $\pi$ as $\pi_r$.
        \end{itemize}
        \item \textbf{Else:} discard round $r$.
    \end{itemize}
}
\textbf{Parameter Estimation and Post-Processing:}
     
Alice and Bob randomly sample valid rounds to estimate $E_\pi$.
If $E_\pi \geq E_{\mathrm{crit}}$, abort; otherwise, use Lehmer
coding and factoradic representation to obtain the raw key $\mathcal{K}$.

\end{algorithm}

\subsection{Protocol implementation framework in near-term settings}

In the proposed protocol, after Bob applies the hidden unitary to the received quantum state, he sends the encoded state back to Alice. To preserve the secrecy of the applied hidden unitary against an eavesdropper and potential quantum man-in-the-middle attacks, Bob discloses the applied unitary only after Alice confirms receipt of the returned quantum state through the authenticated classical channel. Consequently, upon receiving the quantum state, Alice must temporarily store it in a quantum memory while waiting for Bob's announcement. Although the required storage time is short, practical quantum memories with sufficiently long coherence times and high fidelity remain unavailable for near-term implementations \cite{Brennen2015}.

To facilitate practical implementation, we replace this temporary quantum-memory requirement by utilizing a pre-shared secret key. Practical implementations of quantum cryptographic protocols \cite{scarani2009, Portmann2022} commonly assume that the communicating parties initially share a short secret key for authentication purposes. Motivated by this standard assumption, we consider that, for $N$ communication rounds, Alice and Bob share a secret key
\[
M=(m_0,m_1,\ldots,m_{N-1}),
\]
where $m_i\in\{0,1\}$ is associated with the $i$-th communication round. Each bit $m_i$ determines the hidden unitary according to
\[
Q(m_i)=
\begin{cases}
Q_0, & \text{if } m_i=0,\\
Q_1, & \text{if } m_i=1.
\end{cases}
\]

After applying the hidden unitary $Q_{m_i}$, Bob returns the encoded quantum state to Alice. Since Alice also possesses the pre-shared key $M$, she can immediately determine the hidden unitary employed during the $i$-th communication round and apply the corresponding inverse operation $Q_{m_i}^{\dagger}$ without waiting for Bob's classical announcement. Consequently, the temporary quantum-memory requirement is eliminated while preserving the functionality of the original protocol.

Also it is to be noted that, using an initial pre-shared secret key of $N$ bits, Alice and Bob can execute the protocol for $N$ communication rounds and establish a secret key of length
\[
K=N\log_2(n!)
\]
bits. Thus, for $n\geq 3$, the generated secret key is longer than the initial pre-shared key, resulting in secret-key expansion while simultaneously eliminating the requirement for temporary quantum memory. Unlike implementations in which the pre-shared key is used solely for authentication, the initial shared secret in our approach also facilitates practical implementation without reducing the protocol's key-generation capability.

In the following section, we go over the quantum circuits required to carryout this protocol.

\section{Quantum circuits for state preparation and permutation encoding}\label{sectionpermutation}

In this section, we shall focus on the construction of quantum circuits for the preparation of states by Alice and  encoding of permutation by Bob. So in order to construct our quantum circuits, we shall discuss a bit about qudit gates.

Let our qudit system has the standard basis $\{\ket{0},\hdots,\ket{d-1}\}$. Then, from \cite{2024PhRvA.110a2617S}, we consider the following single qudit gates \begin{eqnarray}\label{xgates}
X_{p,q}&=&\left(\sum_{x=0|x\neq p,q}^{d-1}\ket{x}\bra{x}\right)+\left(\ket{p}\bra{q}+\ket{q}\bra{p}\right)\\\nonumber
X_{+a}&=&\left(\sum_{x=0}^{d-1}\ket{x+a \bmod{d}}\bra{x}\right),\\\nonumber
X_{d}&=&\left(\sum_{x=0}^{d-1}\ket{d-x \bmod{d}}\bra{x}\right).
\end{eqnarray}

Obviously, the $X_{p,q}$ gate maps the qudit states $\ket{p}$ (respectively, $\ket{q}$) to $\ket{q}$ (respectively, $\ket{p}$), where $p, q \in \{0,\hdots,d-1\}$. The $X_{+a}$ gate, defines a linear transformation from $\ket{p}$ to $\ket{(a + p) \bmod d}$. Also, $X_d$ is the not-gate in qudit systems. We refer to these single-qudit gates collectively as \textit{qudit-$X$ gates}, where $X \in \{X_{p,q}, X_{+a}| p,q,a\in \mathbb{Z}^{\geq 0}_d\}$. 
Also, following \cite{2024PhRvA.110a2617S}, we have the {two-qudit controlled-$X$ gates} represented by a quantum circuit given by
\begin{eqnarray*}
{\Qcircuit @C=1em @R=.7em {
 &\lstick{A}&\qw& \gate{\alpha} & \qw\\
 &\lstick{B}&\qw& \gate{X} \qwx[-1]& \qw\\}}    
\end{eqnarray*}

Obviously, this gate applies a one-qudit $X$ gate to the target (second) qudit when the control (first) qudit is in the state $\alpha \in \{0,\hdots,d-1\}$. Such a gate is known as the Muthukrishnan–Stroud gate \cite{PhysRevA.62.052309}. For further details on qudit gates, see \cite{2024PhRvA.110a2617S}. With this background, we shall provide a construction with which Alice can prepare her distinct states and Bob can prepare his permutation with a qudit quantum circuit involving qudits. 

Consider the following circuit with which Alice prepares her distinct state.

\begin{eqnarray*}
{\Qcircuit @C=1em @R=.7em {
 &\lstick{0}&\qw& \gate{\makebox[3em]{$X_{0,i_1}$}} & \qw\\
 &\lstick{0}&\qw& \gate{\makebox[3em]{$X_{0,i_2}$}}& \qw\\
 &\lstick{\vdots}&\qw& \gate{\makebox[3em]{$X_{0,i_{\hdots}}$}} & \qw\\
 &\lstick{0}&\qw& \gate{\makebox[3em]{$X_{0,i_{n-1}}$}} & \qw\\
 &\lstick{0}&\qw& \gate{\makebox[3em]{$X_{0,i_n}$}}& \qw\\}}
\end{eqnarray*}
Through this circuit Alice prepares the state $\ket{00\cdots 0}\rightarrow \ket{i_1i_2\cdots i_n}$.

Subsequently, Bob, after receiving the state(s) from Alice, encodes his secret permutation. As, any permutation can be written as product of transposition and a transposition can be implemented using SWAP gates, Bob implements qudit SWAP gates in order to implement his permutation matrix $P_{\pi}$ on Alice's states.  Qudit SWAP gates have been discussed in~\cite{2024PhRvA.110a2617S,GarciaEscartin2013} and the mechanism is as follows.

Let us consider the $\mathrm{CX}_d$ gate defined as follows. For computational bases $\ket{x},\ket{y}$ where $x,y\in \{0,\hdots,d-1\}$

\begin{eqnarray*}
&&|x\rangle|y\rangle \xrightarrow{\mathrm{CX}_d} |x\rangle|x+y\pmod d\rangle,
\end{eqnarray*}

The circuit for $\mathrm{CX}_d$ gate is as follows:

\begin{eqnarray}\label{cxg}
{\Qcircuit @C=1em @R=.7em {
&\lstick{}&\qw&\gate{1}&\gate{2}&\gate{\hdots}&\gate{d-1}&\qw\\
 &\lstick{}&\qw &\gate{{X_{+1}}} \qwx[-1]&\gate{{X_{+2}}} \qwx[-1]&\gate{\hdots} \qwx[-1]&\gate{{X_{+(d-1)}}}\qwx[-1]&\qw\\}}    
\end{eqnarray}

For simplicity, we denote the circuit in Eq. \ref{cxg} as  
\begin{eqnarray*}\label{cx}
{\Qcircuit @C=1em @R=.7em {
&\lstick{}&\qw&\ctrl{1}&\qw\\ &\lstick{}&\qw&\gate{CX_d}&\qw\\}}
\end{eqnarray*}

Then the following circuit~\cite{GarciaEscartin2013} implements a SWAP operation.

\begin{eqnarray}\label{swqap}
{\Qcircuit @C=1em @R=.7em {
 &\lstick{\ket{\psi}}&\qw& \ctrl{1}&\gate{X_d}&\gate{CX_d}&\gate{X_d}&\ctrl{1}&\qw\\
 &\lstick{\ket{\phi}}&\gate{X_d}& \gate{CX_d} &\qw&\ctrl{-1}&\qw&\gate{CX_d}&\qw\\}}    
\end{eqnarray}

This implements a swap on arbitrary states $\ket{\psi}$ and $\ket{\phi}$ since, they are linear combination of computational basis states.  %$p$-th abd $q$-th register. This is because

In short, we denote this circuit in Eq. \ref{swqap} as

 \begin{eqnarray*}\label{Swap1}
\Qcircuit @C=0.25cm @R=.25cm {
\lstick{\ket{\psi}} & \qw \link{1}{1} & & \link{1}{-1} & \rstick{\ket{\phi}} \qw \\
& & \\
\lstick{\ket{\phi}} & \qw \link{-1}{1} & & \link{-1}{-1} & \rstick{\ket{\psi}} \qw}\end{eqnarray*} 

%\begin{eqnarray*}
%&&|x\rangle|y\rangle \xrightarrow{C\bar{X}_{q,p}} |x\rangle|-x-y\rangle,\\
%&&|x\rangle|-x-y\rangle \xrightarrow{C\bar{X}_{p,q}} |-x-(-x-y)\rangle|-x-y\rangle = |y\rangle|-x-y\rangle,\\
%&&|y\rangle|-x-y\rangle \xrightarrow{C\bar{X}_{1,2}} |y\rangle|-y-(-x-y)\rangle = |y\rangle|x\rangle.
%\end{eqnarray*}

Bob applies such qudit SWAP gates or $SWAP^{(d)}$ gates in his circuit by choosing any two out of $n$-registers and putting such a circuit between the two chosen. In this way, Bob can shuffle all of the distinct basis elements sent by Alice and incorporate his permutation $\pi$. 

We shall also provide a circuit that implements the hidden unitaries for both Alice and Bob in the subsequent section. 

\subsection{Alice and Bob's Circuit for Hidden Unitary Operators}
Here, we shall describe how Alice and Bob use quantum circuits in order to implement their respective hidden unitary operations. However, before going into the details, we provide a basic preliminary to understand the mechanism of their circuit constructions. We shall consider a qudit analogue of the qubit rotation gates. Clearly, the qubit rotation gates are given by \begin{eqnarray*}
    &&R_X(\theta)=\bmatrix{\cos{\theta}&\iota \sin{\theta}\\ \iota \sin{\theta}&\cos{\theta}},R_Y(\theta)=\bmatrix{\cos{\theta}&\sin{\theta}\\-\sin{\theta}&\cos{\theta}},\\&& \text{and} 	~ R_Z(\theta)=\bmatrix{e^{\iota \theta}&0\\0&e^{-\iota \theta}}.
\end{eqnarray*} which correspond to rotations of a qubit on the Bloch sphere by an angle $\theta$ about the $X$, $Y$, and $Z$ axes, respectively. Here $\iota=\sqrt{-1}$.

Now since a qudit has dimension $d$, we employ the following elementary qudit gates, first introduced in \cite{PhysRevA.87.012325,Wang2020}. These gates are obtained by restricting qubit rotation operators to a two-dimensional subspace of the qudit while leaving the remaining levels invariant. Accordingly, we define the following \textit{qudit rotation gates}.

Let $p,q\in\{0,\hdots,d-1\},p<q$, then define the qudit $R_X$ gate as the following.

$R_{X(p,q)}(\theta)=\bmatrix{R^{(X)}_{ij}}$ such that

 $R^{(X(p,q))}_{ij}=\begin{cases}
      1,\quad \forall\, i=j,\; i \in \{1,\hdots,d\} \setminus \{p,q\},\\
      \cos{\theta}, i=j\in\{p,q\},\\
      i\sin{\theta}, i=p,j=q,\\
      i\sin{\theta}, i=q,j=p,\\
      0, \text{o.w.}\\
  \end{cases}$

  Similarly, we define the qudit $R_Y$ gate as 
$R_{Y(p,q)}(\theta)=\bmatrix{R^{(Y)}_{ij}}$ such that

 $R^{(Y(p,q))}_{ij}=\begin{cases}
      1,\quad \forall\, i=j,\; i \in \{1,\hdots,d\} \setminus \{p,q\},\\
      \cos{\theta}, i=j\in\{p,q\},\\
      \sin{\theta}, i=p,j=q,\\
      -\sin{\theta}, i=q,j=p,\\
      0, \text{o.w.}\\
  \end{cases}$\\
Finally, we define the qudit $R_Z$ gate as 
$R_{Z(p,q)}(\theta)=\text{diag}(1,\hdots,\underbrace{e^{\iota \theta}}_{\text{$p$-th position}},1,\hdots,\underbrace{e^{-\iota \theta}}_{\text{$q$-th position}},1,\hdots,1)$.
Thus if $i_1,i_2, \hdots,i_d$ denote the $d$ dimensions of a qudit then $R_{S(i_1,i_2)}(\theta)$ denotes the $S\in\{X,Y,Z\}$ qudit (subspace generated by $i_1,i_2$) rotation of the qudit keeping the dimensions $i_3,\hdots,i_d$ fixed. We are using the following gate in sequel which enacts a global phase. $J(\theta) = e^{\iota \theta}I_{d\times d}$. These rotation gates are used to construct quantum circuits for Alice and Bob's unitary matrices.

	We also note that Alice and Bob both uses their respective Haar random matrices denoted
     as $V_r$ and $Q_r$ respectively in Sec.~\ref{section 4}. They both generate Haar random unitaries in the following way. They consider a $d\times d$ complex matrix $\mathcal{M}\in M_{d}(\mathbb{C})$ whose each entries are of the form $a+\iota b$ where $a$ and $b$ and in turn, all such elements are independently chosen from a Gaussian distribution $\sim\mathcal{N}(0,1)$. Then performing a QR decomposition~\cite{Datta2010} on this matrix $\mathcal{M}$, generates $Q$ which is a Haar random unitary~\cite{Mezzadri2007}. Now we shall discuss the mechanism to construct qudit circuits for such matrices. It is of note that a similar approach is applied in~\cite{Fedullo1992OnTE,2024PhRvA.110a2617S} and a decomposition approach using Cartan algebra has been carried out in~\cite{PhysRevA.87.012325}.

\subsection{Decomposition of generic qudit gates into qudit-rotation gates}
 
  One can recall that for a vector $\bmatrix{a\\b}\in \mathbb{C}^2$, there exists a $2\times 2$ special unitary matrix $\bmatrix{\overline{a}&\overline{b}\\-b & a}$ such that $\frac{1}{\sqrt{|a|^2+|b^2|}}\bmatrix{\overline{a}&\overline{b}\\-b & a}\bmatrix{a\\b}=\bmatrix{\sqrt{|a|^2+|b|^2}\\0}$.\\

  It is also easy to note that any $d\times d$ unitary matrix is a single qudit gate. Consider the matrix be $C=\bmatrix{c_{ij}}\in \mathrm{SU}(d)$ such that each $c_{ij}$ is of the form $r_{ij}e^{-i\alpha_{ij}}$ where  $r_{ij}\geq 0$ and $\alpha_{ij}\in \mathbb{R}$. Here we consider $C$ to be a special unitary matrix because every unitary matrix is a special unitary matrix scaled up to a global phase, i.e if $U\in \mathrm{U}(d)$, then $U=J(\phi)\tilde{U}$ where $\tilde{U}\in \mathrm{SU}(d)$.

  Let us also define the matrix $M^{(p,q)}=\bmatrix{m^{(p,q)}_{ij}}_{d\times d}$ such that 
  $m^{(p,q)}_{ij}=\begin{cases}
      1,\forall i=j,i\in{0,\hdots,d-1\}\setminus \{p,q\}},\\
      \frac{r_{pp}}{\sqrt{r_{pp}^2+r_{qp}^2}}e^{\iota \alpha_{pp}}, i=p,j=p,\\
      \frac{r_{pp}}{\sqrt{r_{pp}^2+r_{qp}^2}}e^{-\iota \alpha_{pp}}, i=q,j=q,\\
     \frac{r_{qp}}{\sqrt{r_{pp}^2+r_{qp}^2}}e^{\iota \alpha_{qp}}, i=p,j=q,\\
      \frac{-r_{qp}}{\sqrt{r_{pp}^2+r_{qp}^2}}e^{-\iota \alpha_{qp}}, i=q,j=p,\\
  \end{cases}$ where $p<q,p,q\in\{0,\hdots,d-1\}. $

  Hence, by left multiplying the matrix $C$ by $M^{(0,d-1)}$, we get \begin{eqnarray*}
      M^{(0,d-1)}C=\bmatrix{\sqrt{r_{00}^2+r_{d-1,0}^2}&\times&\times&\hdots&\times\\c_{10}&\times&\times&\hdots&\times\\\vdots&\times&\times&\hdots&\times\\c_{d-2,0}&\times&\times&\hdots&\times\\0&\times&\times&\hdots&\times}.
  \end{eqnarray*} We also note that $M^{(0,d-1)}$ can be written as \begin{eqnarray*}
      M^{(0,d-1)}:=M^{(0,d-1)}(\theta_{0,d-1},\phi_{0,d-1},\psi_{0,d-1})=\bmatrix{m^{(0,d-1)}_{ij}}_{d\times d}. 
  \end{eqnarray*} 
  such that 

   $m^{(0,d-1)}_{ij}=\begin{cases}
      1,\forall i=j,i\in{0,\hdots,d-1\}\setminus \{0,d-1\}},\\
      \cos{\theta_{0,d-1}}e^{\iota \phi_{(0,d-1)}}, i=0,j=0,\\
     \cos{\theta_{0,d-1}}e^{-\iota \phi_{(0,d-1)}}, i=d-1,j=d-1,\\
     \sin{\theta_{0,d-1}}e^{\iota \psi_{(0,d-1)}}, i=0,j=d-1,\\
      -\sin{\theta_{0,d-1}}e^{-\iota \psi_{(0,d-1)}}, i=d-1,j=0,\\
  \end{cases}$ where $\theta_{0,d-1}=\arctan{\frac{r_{d-1.0}}{r_{00}}},\phi_{0,d-1}=\alpha_{00},\psi_{0,d-1}=\alpha_{d-1,0}$.\\ 
  
  %\bmatrix{\cos{\theta_1}e^{i\phi_1}&0&\sin{\theta_1}e^{i\psi_1}\\0&1&0\\-\sin{\theta_1}e^{-i\psi_1}&0&\cos{\theta_1}e^{-i\phi_1}}
  
  Also, from Z-Y-Z decomposition \cite{Nielsen:2012yss}, we observe that 
\begin{eqnarray*}\label{M02}
    &&M^{(0,d-1)}(\theta_{0,d-1},\phi_{0,d-1},\psi_{0,d-1}) \\
    &&= R_{Z(0,d-1)}\left(\frac{\phi_{0,d-1}+\psi_{0,d-1}}{2}\right) \\
    &&\times R_{Y(0,d-1)}(\theta_{0,d-1}) R_{Z(0,d-1)}\left(\frac{\phi_{0,d-1}-\psi_{0,d-1}}{2}\right).
\end{eqnarray*}
Similarly, left multiplying the matrix $M^{(0,d-1)}C$ by the matrix $M^{(0,d-2)}(\theta_{0,d-2},\phi_{0,d-2},\psi_{0,d-2})$, where  $\theta_{0,d-2}=\arctan{\frac{r_{d-2.0}}{\sqrt{r_{00}^2+r_{d-1,0}^2}}},\phi_{0,d-2}=0,\psi_{0,d-2}=\alpha_{d-2,0}$ we obtain \begin{eqnarray*}
M^{(0,d-2)}M^{(0,d-1)}C=\bmatrix{\sqrt{r_{00}^2+r_{d-1,0}^2+r_{d-2,0}^2}&\times&\hdots&\times\\c_{10}&\times&\hdots&\times\\\vdots&\times&\hdots&\times\\c_{d-3,0}&\times&\hdots&\times\\0&\times&\hdots&\times\\0&\times&\hdots&\times},
\end{eqnarray*} and similarly, from Z-Y-Z decomposition again, we have 
\begin{eqnarray*}
     &M^{(0,d-2)}(\theta_{0,d-2},0,\psi_{0,d-2})
     = R_{Z(0,d-2)}\left(\frac{\psi_{0,d-2}}{2}\right)\\&\times R_{Y(0,d-2)}
     \left(\theta_{0,d-2}\right)R_{Z(0,d-2)}\left(\frac{-\psi_{0,d-2}}{2}\right).
\end{eqnarray*}
 
Continuing in this way, each time, we choose an appropriate $M^{(p,q)}$ where $p<q, p,q\in\{0,\hdots,d-1\}$ and appropriate $\theta$, $\phi$ and $\psi$ such that, by multiplying of these matrices with $C$, one gets an upper triangular matrix $R$. However, $R$ is also special unitary since all $M$'s and $C$ are special unitary. Hence $R$ is a special unitary matrix which is diagonal. Further, as we have observed that continuing in this way, the diagonal entries, yield real values. Also using the fact that $\sum_{i}r_{ij}^2=1$ (since $C$ is special unitary), we see that $R$ eventually becomes the Identity matrix $I_{d\times d}$. Hence, we get the following identity.
\begin{eqnarray*}
 \left(\prod_{p,q\in\{0,\hdots,d-1\}p<q} M^{(p,q)}\right)C=I.   
\end{eqnarray*}
Thus,
\begin{eqnarray*}
C=\left(\prod_{p,q\in\{0,\hdots,d-1\}p<q} M^{(p,q)}\right)^\dagger,   
\end{eqnarray*} where $\dagger$ denotes the Hermitian operation. In this way, using  qudit analogue of the qubit Z-Y-Z decomposition, and by further decomposition of the complex rotations $M$, Alice and Bob can construct their respective circuits for the hidden unitaries $V_r$ and $Q_r$. In the following section, we explore how we order the permutations so that they can act as secret key strings.

\section{Permutation-Based Key String Generation}
\label{sec:qpp_integration} 

In this section, we demonstrate how permutations generated in the proposed protocol can serve as secret key strings along with highlighting applications to other cryptographic protocols. 

First, we provide a canonical ordering of Permutations, using which, we can generate our secret key string.

\subsection{Canonical Ordering of Permutations} \label{sec:Canonical Ordering of Permutations}

In order to establish a canonical ordering on the symmetric group $S_n$, we employ the Lehmer code \cite{Diallo2020PermutationLV} representation together with the factorial (factoradic) number system \cite{Laisant1888}. Intuitively, the Lehmer code acts as a positional counting mechanism that quantifies how many smaller elements appear to the right of each entry in a permutation.

Let $\pi \in S_n$. The Lehmer code $L(\pi) = (L_1,\dots,L_n)$ is defined component-wise as
\begin{equation*}
L_i = \left| \left\{ j \in \{i+1,\dots,n\} : \pi(j) < \pi(i) \right\} \right|,
\quad i = 1,\dots,n,
\end{equation*}
where each $L_i \in \{0,1,\dots,n-i\}$. 

The sequence $(L_1,\dots,L_n)$ forms the digits of the factoradic representation, in which any integer $r \in \{0,\dots,n!-1\}$ admits a unique expansion of the form
\begin{equation*}
r = \sum_{i=1}^{n} L_i (n-i)!,
\quad \text{with } L_i \in \{0,1,\dots,n-i\}.
\end{equation*}
This establishes a bijection between $S_n$ and the integer set $\{0,1,\dots,n!-1\}$, yielding the ranking function,
\begin{equation*}
\mathrm{rank}(\pi) = \sum_{i=1}^{n} L_i (n-i)!.
\end{equation*}
Since both the Lehmer code and the factoradic expansion are unique, this mapping is invertible and induces a canonical total ordering on $S_n$. If $\mathrm{rank}(\pi)=0$, $\pi$ is the identity permutation.
%The reconstructed permutation from Alice’s measurement is used as the key symbol.
\subsubsection{Example}

Consider a single round of the protocol with $d=5$ and $n=4$. Alice selects a tuple $(0,2,4,1) \in \mathcal{E}_{4,5}$ and prepares
$
|\Psi\rangle = \bigotimes_{k=1}^4 V_r |i_k\rangle.
$
Bob selects a permutation $\pi \in S_4$ such that
$(i_{\pi^{-1}(1)},\ldots,i_{\pi^{-1}(4)}) = (2,1,0,4),$
and applies $P_\pi$ followed by $Q_r^{\otimes 4}$:
\[
|\Psi'\rangle = \bigotimes_{k=1}^4 Q_rV_r |i_{\pi^{-1}(k)}\rangle.
\]
After applying $Q_r^\dagger$ and $V_r^\dagger$, Alice recovers
$(2,1,0,4),$

Hence, Alice prepares
\[
(i_1,i_2,i_3,i_4) = (0,2,4,1),
\]
and obtains
\[
(j_1,j_2,j_3,j_4) = (2,1,0,4).
\]

The reconstruction proceeds by matching each $j_k$ with its position in the original tuple:

\begin{center}
\begin{tabular}{c|c|c}
Position $k$ & Measured value $j_k$ & Match in $(i_1,i_2,i_3,i_4)$ \\ \hline
1 & 2 & $i_2 \;\Rightarrow\; \pi^{-1}(1)=2$ \\
2 & 1 & $i_4 \;\Rightarrow\; \pi^{-1}(2)=4$ \\
3 & 0 & $i_1 \;\Rightarrow\; \pi^{-1}(3)=1$ \\
4 & 4 & $i_3 \;\Rightarrow\; \pi^{-1}(4)=3$
\end{tabular}
\end{center}

Thus,
\[
\pi^{-1} =
\begin{pmatrix}
1 & 2 & 3 & 4 \\
2 & 4 & 1 & 3
\end{pmatrix},
\quad
\pi =
\begin{pmatrix}
1 & 2 & 3 & 4 \\
3 & 1 & 4 & 2
\end{pmatrix}
= (1\;3\;4\;2).
\]
The permutation is given in cycle notation as $\pi = (1\,3\,4\,2) \in S_4$, which acts as
\[
\pi(1)=3,\quad \pi(2)=1,\quad \pi(3)=4,\quad \pi(4)=2.
\]

The Lehmer code $L(\pi) = (L_1,L_2,L_3,L_4)$ is defined by
\begin{equation*}
L_i = \left| \{ j > i \mid \pi(j) < \pi(i) \} \right|.
\end{equation*}

We compute each component by comparing the values of $\pi(j)$ for $j>i$:
\begin{align*}
L_1 &= 2, \quad \text{since } \{\pi(2),\pi(3),\pi(4)\} = \{1,4,2\}, \\
L_2 &= 0, \quad \text{since } \{\pi(3),\pi(4)\} = \{4,2\} \text{ and none are } < 1, \\
L_3 &= 1, \quad \text{since } \{\pi(4)\} = \{2\} \text{ and } 2 < 4, \\
L_4 &= 0.
\end{align*}

Thus, the Lehmer code is
\begin{equation*}
L(\pi) = (2,0,1,0).
\end{equation*}

The corresponding rank in the factoradic number system is computed as:
\begin{align*}
\mathrm{rank}(\pi)
&= \sum_{i=1}^{4} L_i (4-i)! \\
&= 2\cdot 3! + 0\cdot 2! + 1\cdot 1! + 0\cdot 0! \\
&= 13.
\end{align*}

Since $|S_4| = 24$, the binary encoding requires
\begin{equation*}
k = \left\lceil \log_2(24) \right\rceil = 5 \text{ bits}.
\end{equation*}

Hence, the permutation is encoded as
\begin{equation*}
13 \;\longmapsto\; 01101.
\end{equation*}
This procedure yields the raw binary sequence, which serves as the classical input for subsequent privacy amplification to distill a secure cryptographic key.

\begin{remark}
    The sequence of permutations $(\pi_1, \pi_2, \dots, \pi_n)$ generated by the proposed protocol can be directly used as a pre-shared key in the Quantum Permutation Pad (QPP)\cite{Kuang_2020}. In this setting, each permutation is applied as a unitary relabeling of the computational basis, enabling encryption of quantum states in a natural and structure-preserving manner. Moreover, the bit string can also be used as a secret in other classical schemes, which highlights the flexibility of our protocol as a unified key generation mechanism for both quantum and classical cryptographic applications.
\end{remark}
In the following section, we provide the security analysis of our proposed protocol.

\section{Security analysis of the protocol} \label{Security}
In this section, we provide the security proof of the proposed protocol from an information theoretic perspective.\\

\subsection{Eve's attack on the Quantum channel} \label{Eve's attack model}
We model Eve as an adversary with unrestricted access to the quantum channels, capable of performing joint unitary interactions and retaining quantum side information. Due to the two-way transmission structure, information leakage can arise from both the forward and backward channels. To quantify Eve’s accessible information, we analyze her attacks on both the forward and backward channels, which are described in Sec.~\ref{sec.(Alice to Bob)} and Sec.~\ref{sec.(Bob to Alice)}, respectively.\\

\subsubsection{Eve's attack on the Forward Quantum channel \\(Alice $\rightarrow$ Bob)} \label{sec.(Alice to Bob)} As discussed in Sec.~\ref{section 4} and Sec.~\ref{sectionpermutation}, Alice's unitary preparation $V_r \in \mathsf{SU}(d)$ is chosen independently and randomly in each round and is never revealed. Consequently, Eve has no information about the basis in which each qudit is encoded.

Under this constraint, Eve’s attack must be independent of Alice’s basis choice and it must treat all input states uniformly. Therefore, we model Eve’s attack using a symmetric universal cloning unitary as described in the Sec.~\ref{SUQCM}. Let us consider a single communication round $r$. 
Alice prepares $n \le d$ qudits \[
|\psi_{r,k}\rangle = V_r |i_k\rangle, \qquad k=1,\dots,n.
\] 
Let $U_{BE}$ be the cloning unitary used by Eve, where $B$ stands for the system sent by Alice to Bob and $E$ stands for Eve's system. Then, after Eve's attack, the joint state is,
\[
\rho_{BE}^{(r,k)}
=
U_{BE}
|\psi_{r,k}\rangle\langle\psi_{r,k}|
U_{BE}^\dagger.
\]
Explicitly, $\rho_{BE}^{(r,k)}$ has the following form,
\begin{widetext}
\begin{eqnarray*}
\rho_{BE}^{(r,k)}
=
\frac{1}{2(d+1)}
\Big(
2\,(V_r|i_k\rangle \otimes V_r|i_k\rangle)(
\langle i_k|V_r^{\dagger} \otimes \langle i_k|V_r^{\dagger}) 
+
(V_r|i_k\rangle\langle i_k|V_r^{\dagger})\otimes I
+
I\otimes (V_r|i_k\rangle\langle i_k|V_r^{\dagger})
\Big).
\end{eqnarray*}
After this forward-channel attack, Eve sends system $B$ to Bob and retains system $E$ for herself in a quantum memory~\cite{PhysRevLett.100.160501}.
After Bob's encoding in Eq. \ref{schur}, the joint state becomes
\begin{eqnarray} \label{State with unitary}
\rho_{BE}^{(r,k,\pi,Q_r)}=(Q_r\otimes I) \, (\rho_{BE}^{(r,k,\pi)}) \, (Q_r^{\dagger}\otimes I),
\end{eqnarray}
where,

\begin{eqnarray*}
\rho_{BE}^{(r,k,\pi)}=
\frac{1}{2(d+1)}
\Big(
2\,(V_r|i_{\pi^{-1}(k)}\rangle \otimes V_r|i_k\rangle) (
\langle i_{\pi^{-1}(k)}|V_r^{\dagger}\otimes\langle i_k|V_r^{\dagger})
+
(V_r|i_{\pi^{-1}(k)}\rangle\langle i_{\pi^{-1}(k)}|V_r^{\dagger})\otimes I
+
I\otimes (V_r|i_k\rangle\langle i_k|V_r^{\dagger})
\Big).
\end{eqnarray*}
\end{widetext}
Now, we describe Eve's attack using same UQCM in the backward channel. 

\subsubsection{Eve's attack on the Backward Quantum channel
(Bob$\rightarrow$ Alice)} \label{sec.(Bob to Alice)}

After Bob applies the permutation encoding and hidden unitary $Q_r$ as mentioned in Eq. \eqref{schur}, the joint
state shared by Bob and Eve for the $k$-th qudit ($1\leq k\leq n$) in round $r$ is

\begin{widetext}\small 
\begin{eqnarray}\hspace{-1.6cm} \label{eqn 23}
\rho_{BE}^{(r,k,\pi,Q_r)}=
\frac{1}{2(d+1)}
\Big(
2(\,Q_rV_r|i_{\pi^{-1}(k)} \rangle \otimes V_r|i_k\rangle)
(\langle i_{\pi^{-1}(k)}|V_r^{\dagger}Q_r^{\dagger}\otimes \langle i_k|V_r^{\dagger}) \nonumber\\
+
(Q_rV_r|i_{\pi^{-1}(k)}\rangle\langle i_{\pi^{-1}(k)}|V_r^{\dagger}Q_r^{\dagger})\otimes I
+
I\otimes (V_r|i_k\rangle\langle i_k|V_r^{\dagger})
\Big).
\end{eqnarray}
\end{widetext}\normalsize

Bob now sends the qudit back to Alice. Eve performs another universal
$1\rightarrow2$ cloning attack on the returning system $B$ using a
unitary $U_{BE'}$, where $E'$ denotes Eve's new probe. The global state thus becomes

\[
\rho_{BEE'}^{(r,k,\pi,Q_r)}
=
U_{BE'}
\left(
\rho_{BE}^{(r,k,\pi,Q_r)} \otimes |0\rangle_{E'}\langle0|
\right)
U_{BE'}^\dagger .
\]

To determine the state finally received by Alice, we trace out Eve's two
ancilla systems $E$ and $E'$,

\begin{eqnarray}\label{Eqaution 15}
\rho_B^{(r,k,\pi,Q_r)}
=
\mathrm{Tr}_{EE'}
\left(
\rho_{BEE'}^{(r,k,\pi,Q_r)}
\right).    
\end{eqnarray}

Applying the map in Eq. \ref{eqn 23}, to the reduced state of system $B$  mentioned in Eq. \ref{Eqaution 15} after the forward and backward attack yields

\[
\rho_B^{(r,k,\pi,Q_r)}
=
\eta^2
Q_rV_r|i_{\pi^{-1}(k)}\rangle
\langle i_{\pi^{-1}(k)}|
V_r^\dagger Q_r^{\dagger}
+
(1-\eta^2)\frac{I}{d}.
\]
It is to be noted that here the shrinking factor is $\eta^2$ rather than $\eta$ due to both forward and backward attack.
Thus the state received by Alice is a depolarized version of the ideal
state

\[
|\psi_{r,k}\rangle
=
Q_rV_r|i_{\pi^{-1}(k)}\rangle 
\]
with shrinking factor $\eta^2$.

To quantify the correctness of the state received by Alice after the two-way transmission, we use quantum fidelity, which measures the overlap between the ideally expected state and the actual state obtained in the presence of Eve’s both channel cloning attack in the following section.

\subsubsection{Fidelity of the State Received by Alice}

\noindent The fidelity between the expected state $|\psi_{r,k}\rangle\langle \psi_{r,k}|$ and the
state $\rho_B^{(r,k,\pi,Q_r)}$ received by Alice is

\begin{eqnarray}\label{fidelity}
F
=
\langle \psi_{r,k}|
\rho_B^{(r,k,\pi,Q_r)}
|\psi_{r,k}\rangle .
\end{eqnarray}

Substituting the expression $\rho_B^{(r,k,\pi)}$ in Eq. \ref{fidelity}, we get the following.

\[
F
=
\eta^2 + \frac{1-\eta^2}{d}.
\]

Substituting

\[
\eta=\frac{d+2}{2(d+1)},
\]

we obtain the following expression

\begin{eqnarray*}
    F
=
\left(\frac{d+2}{2(d+1)}\right)^2
+
\frac{1}{d}
\left(
1-
\left(\frac{d+2}{2(d+1)}\right)^2
\right).
\end{eqnarray*}

%\]

The above expression represents the fidelity of the state received by Alice when Eve performs cloning attacks on both the forward and backward quantum channels. This fidelity serves as the key quantity for deriving the eavesdropper detection probability in the subsequent section.
\begin{figure}
    \centering
    \includegraphics[width=1\linewidth]{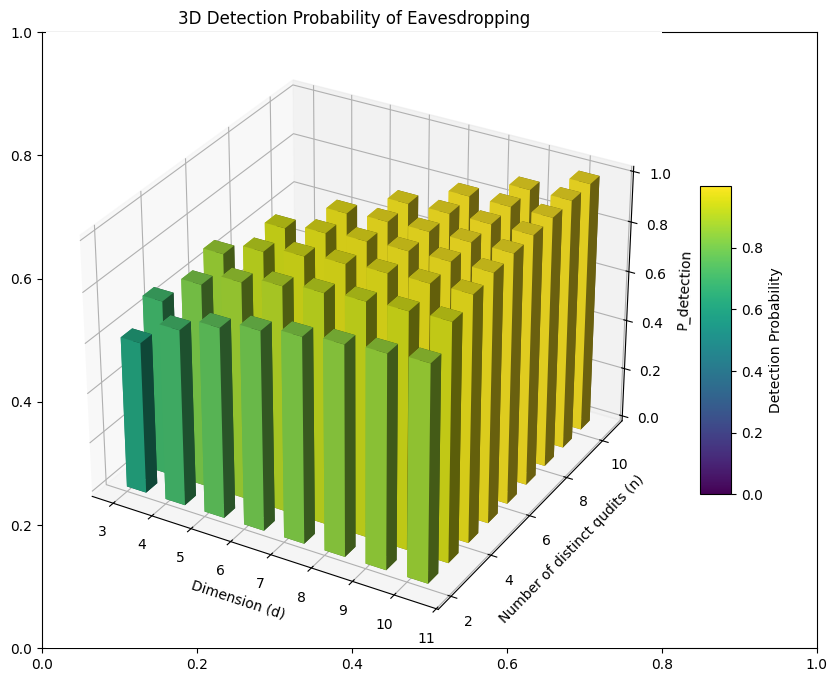}
    \caption{Detection probability as a function of qudit dimension $d$ and number of distinct qudits $n$. The minimum detection probability occurs at low-dimensional and small-block regimes (e.g., $d=3$, $n=2$), corresponding to the shortest bars. In contrast, the maximum detection probability is achieved at higher dimensions and larger block sizes (e.g., $d=10$, $n=8$), where the bars reach their peak values, approaching unity. This demonstrates that increasing both $d$ and $n$ significantly enhances Eve detection capability.}
    \label{fig:1}
\end{figure}

\subsubsection{Detection Probability of Eavesdropping} \label{Detection Probability of}

Our protocol utilizes a two-step mechanism to detect eavesdropping subset verification followed by statistical parameter estimation. We first describe the detection mechanism under a full cloning attack, and then generalize it to a more realistic parmetrized attack model.

\textit{Step 1: Subset Verification.}
The receiver, Alice, accepts a block of $n$ qudits only if it forms a valid permutation of the initially prepared distinct-tuple symbols. For a block to be accepted, the qudits must either remain undisturbed or experience a specific combination of errors that maps them to another valid permutation (i.e., a derangement of a subset of symbols). 

Under a full $1 \rightarrow 2$ symmetric universal quantum cloning machine (UQCM) attack with single-qudit fidelity $F$, the total probability of accepting a block is given by
\begin{equation} \label{eq:P_accept_full}
P_{\mathrm{accept}} = F^n + \sum_{k=2}^{n} \binom{n}{k} \mathcal{D}_k F^{n-k} \left( \frac{1 - F}{d - 1} \right)^k,
\end{equation}
where $\mathcal{D}_k$ denotes the number of derangements of $k$ elements. 

The intuition is that most cloning-induced errors either create duplicate symbols or map outside the valid alphabet (since $d \ge n$), both of which violate the permutation constraint and are therefore rejected deterministically. Only highly structured error patterns derangements can pass this check. Thus, the round abort (detection) probability is
\begin{equation*}
P_{\mathrm{detection}} = 1 - P_{\mathrm{accept}}.
\end{equation*}

\textit{Step 2: Parameter Estimation.}
Errors that preserve the permutation structure bypass subset verification and must be detected at the classical level. By publicly comparing a random subset of accepted blocks, Alice and Bob estimate the observable permutation error rate,
\begin{equation}\label{Error}
E_\pi = \frac{P_{\mathrm{accept}} - F^n}{P_{\mathrm{accept}}}.
\end{equation}
If the measured error rate exceeds the critical threshold $E_{\mathrm{crit}}$ (defined in Sec.~\ref{sec:secret_key_rate}), the protocol is aborted.

Fig.~\ref{fig:1} illustrates how the detection probability $P_{\mathrm{detection}}$ depends on the qudit dimension $d$ and the number of qudits $n$ (with $n \le d$). The minimum detection probability occurs in the low-dimensional, small-block regime (e.g., $d=3$, $n=2$), where fewer constraints exist on admissible errors. As $n$ increases for fixed $d$, the probability that a random error pattern forms a valid permutation decreases rapidly, leading to a sharp increase in detection probability. 

Similarly, increasing the dimension $d$ enlarges the available alphabet, making it more likely that cloning errors map outside the valid symbol set or create invalid repetitions. The detection probability therefore approaches unity for moderate-to-large values of $d$ and $n$. Overall, the Fig.~\ref{fig:1} demonstrates that larger block sizes and higher-dimensional systems significantly enhance eavesdropping detectability.

\textit{Parameterized Attack Model.}
A rational eavesdropper may avoid immediate detection by applying the cloning attack only with probability $p \in [0,1]$, leaving the system untouched otherwise. This defines a convex mixture of the identity channel and the cloning channel. The resulting effective single-qudit fidelity becomes
\begin{equation*}
F_p = (1-p)\cdot 1 + p \cdot F = 1 - p(1 - F).
\end{equation*}

Replacing $F$ with $F_p$ in Eq.~\eqref{eq:P_accept_full}, the generalized acceptance probability is
\begin{equation} \label{eq:P_accept_p}
P_{\mathrm{accept}}(p) = F_p^n + \sum_{k=2}^{n} \binom{n}{k} \mathcal{D}_k F_p^{n-k} \left( \frac{1 - F_p}{d - 1} \right)^k.
\end{equation}
Accordingly, the detection probability and observable error rate become
\begin{equation*}
P_{\mathrm{detection}}(p) = 1 - P_{\mathrm{accept}}(p),
\end{equation*}
and
\begin{equation}\label{Error_pi}
E_\pi(p) = \frac{P_{\mathrm{accept}}(p) - F_p^n}{P_{\mathrm{accept}}(p)},
\end{equation}
respectively.

The case $p=1$ recovers the full UQCM attack, while smaller values of $p$ model a less detected adversary who trades off information gain against detection risk. 
The quantities $E_\pi(p)$ and $P_{\mathrm{detection}}(p)$ derived above play a central role in the security analysis of the protocol. The observable permutation error rate $E_\pi(p)$ serves as the effective noise parameter of the channel.

On the other hand, the detection probability $P_{\mathrm{detection}}(p)$ quantifies the likelihood of aborting the protocol under adversarial intervention in Step 1, providing an operational measure of robustness. A high value of $P_{\mathrm{detection}}(p)$ ensures that strong attacks (large $p$) are identified and discarded early, while weaker attacks (small $p$) manifest as an increase in $E_\pi(p)$ and are subsequently filtered through the key rate condition.

Therefore, the protocol remains secure by enforcing the threshold condition beyond which the secret key rate vanishes (explicitly described in Sec.~\ref{sec:secret_key_rate}) and the protocol is aborted. This establishes a direct link between physical disturbance, statistical detection, and information-theoretic security.

\subsection{Holevo Bound on Eve’s Information About the Permutation} \label{Haar}

Without loss of generality, we analyze Eve’s maximal information gain using the joint state shared between Bob and Eve, denoted by $\rho_{BE}$, rather than explicitly considering the joint state of Eve’s probe systems $\rho_{EE'}$. 

This approach is sufficient because any information that Eve can extract from her ancilla systems is already encoded in the correlations between Bob’s system and Eve’s system. Therefore, bounding Eve’s accessible information from $\rho_{BE}$ provides an upper bound on the information obtainable from $\rho_{EE'}$. In other words, analyzing $\rho_{BE}$ corresponds to a worst-case scenario for Eve’s information gain. This technique has also been employed in previous analyses of two-way QKD protocols~\cite{PhysRevA.84.042344,PhysRevA.92.052317}.

From Eve's perspective, the quantum state she accesses is a mixture over all possible preparation unitaries. This is because she does not know the specific choice of $V_r \in \mathrm{SU}(d)$ made by Alice. We use Haar average to mathematically model Eve's lack of knowledge about Alice's secret and random preparation basis. 

Formally, this corresponds to averaging the two-qudit state over the Haar measure $d\mu(V_r)$ on the unitary group,
\begin{equation}\label{haar ensemble}
\bar{\rho}_{BE}^{(k,\pi,Q_r)}
=
\int_{\mathsf{SU}(d)} 
\rho_{BE}^{(r,k,\pi,Q_r)} \, d\mu(V_r).
\end{equation}
From Eq. \ref{State with unitary} and Eq. \ref{haar ensemble}, we can say that, 
\begin{eqnarray} \label{New state with unitary}
\bar{\rho}_{BE}^{(k,\pi,Q_r)} = Q_r\otimes I(\bar{\rho}_{BE})^{(k,\pi)}Q_r^{\dagger }\otimes I,
\end{eqnarray}
where,
\begin{equation} \label{haar1}
\bar{\rho}_{BE}^{(k,\pi)}
=
\int_{\mathrm{SU}(d)} 
\rho_{BE}^{(r,k,\pi)} \, d\mu(V_r).
\end{equation}

Eq.~\ref{New state with unitary} is true because $Q_r$ is independent of $V_r$.

Hence the joint state in the backward channel accessible by Eve is,
\begin{equation*}
{\rho}_{BE}^{\pi,Q_r}
=
Q_r^{\otimes n}\big(\bigotimes_{k=1}^{n}
\bar{\rho}_{BE}^{(k,\pi)}\big)Q_r^{\dagger{\otimes n}}= Q_r^{\otimes n}
{\rho}_{BE}^{\pi}Q_r^{\dagger{\otimes n}},
\end{equation*}
where ${\rho}_{BE}^{\pi}=\bigotimes_{k=1}^{n}
\bar{\rho}_{BE}^{(k,\pi)}$.
Since, the von Neumann entropy~\cite{Nielsen:2012yss} of a quantum state $\rho$, defined as
\[
S(\rho) = - \mathrm{Tr}\!\left(\rho \log \rho \right),
\]
where $\mathrm{Tr}$ denotes the trace operation, and is invariant under unitary transformations and $Q_r$ is also chosen independently of the permutation $\pi$, we have the following:
\[
S\!\Big(\sum_{\pi \in S_n} P(\pi)\, {\rho}^{\pi,Q_r}_{BE}\Big)
=
S\!\Big(\sum_{\pi \in S_n} P(\pi)\, {\rho}^{\pi}_{BE}\Big),
\]
$$S({\rho}^{\pi,Q_r}_{BE}) = S({\rho}^{\pi}_{BE}),$$

Thus,the Holevo information between the permutation and Eve~\cite{651037,Nielsen:2012yss},
\[ 
\chi'(\pi:E)
=
S\!\Big(\sum_{\pi} P(\pi)\,\rho_{BE}^{\pi,Q_r}\Big)
-
\sum_{\pi} P(\pi)\, S(\rho_{BE}^{\pi,Q_r}),
\]
can equivalently be evaluated using the Haar-averaged ensemble $\{{\rho}^{\pi}_{BE}\}$, i.e.
\begin{eqnarray} \label{Eve's holevo about pi}
\chi'(\pi:E)
=
S\!\Big(\sum_{\pi} P(\pi)\,\rho_{BE}^{\pi}\Big)
-
\sum_{\pi} P(\pi)\, S(\rho_{BE}^{\pi}).
\end{eqnarray}

Now, we derive the explicit form of $\rho_{BE}^{(r,k,\pi)}$. After Haar averaging from Eq.~\eqref{Eqaution 15} and Eq.~\eqref{haar1}, we get
\begin{widetext}
\begin{eqnarray} \label{Average Term}
\bar{\rho}_{BE}^{(k,\pi)}
=
\frac{1}{2(d+1)}
\int_{\mathsf{SU}(d)} 
&&\Big(
2\,(V_r|i_{\pi^{-1}(k)}\rangle \otimes V_r|i_k\rangle)(
\langle i_{\pi^{-1}(k)}|V_r^{\dagger}\otimes\langle i_k|V_r^{\dagger})
\nonumber\\&&
+
V_r|i_{\pi^{-1}(k)}\rangle\langle i_{\pi^{-1}(k)}|V_r^{\dagger}\otimes I
+
I\otimes V_r|i_k\rangle\langle i_k|V_r^{\dagger}
\Big)
\, d\mu(V_r).
\end{eqnarray}
\end{widetext}

By Schur-Weyl duality mentioned in Sec.~\ref{Sec. 2}, the first term of the averaged state, being in the commutant algebra of the collective action $V_r \otimes V_r$, can be spanned by $I$ and $F$ and hence by the projectors onto the symmetric and antisymmetric subspaces,
\[
P_{\mathrm{sym}} = \frac{1}{2}(I+\mathsf{F}), \qquad
P_{\mathrm{asym}} = \frac{1}{2}(I-\mathsf{F}).
\]
The other two terms of the averaged state simplify to scalar multiples of the identity, as they lie in the commutant algebra of $V_r \otimes I$ and $I \otimes V_r$, respectively. An explicit calculation (see Appendix~\ref{Appendix A}) shows that Haar averaging removes all dependence on the specific basis vectors.

It is of note that, after Haar averaging (details in Appendix~\ref{Appendix A} ), the density matrix is entirely spanned by $P_{\mathrm{sym}}$ and $P_{\mathrm{asym}}$. From Eve's perspective, the Haar-averaged state $\bar{\rho}_{BE}^{(k,\pi)}$ therefore takes only two possible forms, depending on the action of the permutation $\pi$ on the index $k$. In particular, if $k$ is a fixed point of the permutation, i.e., $\pi^{-1}(k)=k$, the averaged state is
\begin{equation}\label{equation fix}
\bar\rho_{BE}^{\mathrm{fix}}
=
\frac{d+3}{d(d+1)^2}\,P_{\mathrm{sym}}
+
\frac{1}{d(d+1)}\,P_{\mathrm{asym}}.
\end{equation}
On the other hand, if the permutation moves the index $k$, i.e. $\pi^{-1}(k)\neq k$, the averaged state becomes
\begin{equation}\label{equation move}
\bar\rho_{BE}^{\mathrm{mov}}
=
\frac{d+2}{d(d+1)^2}\,P_{\mathrm{sym}}
+
\frac{1}{(d+1)(d-1)}\,P_{\mathrm{asym}},
(\pi^{-1}(k)\neq k).
\end{equation}

Physically, these two states correspond to whether Bob's encoding leaves the label $k$ ($k$-th qudit) unchanged (a fixed point) or maps it to a different label. After Haar averaging, Eve cannot access the underlying basis information and can only distinguish between these two possibilities through the different weights of the symmetric and antisymmetric components of the joint state.

Accordingly, in each round of the protocol Alice sends $n$ quantum systems. For each
position $k\in\{1,\dots,n\}$ the Haar–averaged state observed by Eve is
either $\bar\rho_{BE}^{\mathrm{fix}}$ if $\pi^{-1}(k)=k$, or
$\bar\rho_{BE}^{\mathrm{mov}}$ if $\pi^{-1}(k)\neq k$. Therefore, the
global state corresponding to the $n$ transmitted systems is

\begin{equation*}
{\rho}_{BE}^{\pi}
=
\bigotimes_{k=1}^{n}
\bar{\rho}_{BE}^{(k,\pi)},
\end{equation*}

where
\begin{equation*}
\bar{\rho}_{BE}^{(k,\pi)} =
\begin{cases}
\bar\rho_{BE}^{\mathrm{fix}}, & \pi^{-1}(k)=k,\\[4pt]
\bar\rho_{BE}^{\mathrm{mov}}, & \pi^{-1}(k)\neq k .
\end{cases}
\end{equation*}

Let $S=f(\pi)$ denote the classical variable describing this
fixed–point pattern.

The function $f(\pi)$ denotes the mapping that extracts the fixed–point
pattern of a permutation $\pi$. For a permutation $\pi$ acting on
$\{1,\dots,n\}$, we define
\[
S = f(\pi) = (S_1,S_2,\dots,S_n),
\]
where
\[
S_k =
\begin{cases}
1, & \pi^{-1}(k)=k \quad (\text{fixed point}),\\
0, & \pi^{-1}(k)\neq k \quad (\text{moved}).
\end{cases} \label{fixed point}
\]

Thus $f(\pi)$ records which positions remain unchanged under the
permutation. For example, if
\[
\pi =
\begin{pmatrix}
1 & 2 & 3 & 4 & 5 \\
1 & 3 & 2 & 4 & 5
\end{pmatrix},
\]
then the fixed points are $1,4,5$, and therefore
\[
f(\pi)=(1,0,0,1,1).
\]
All permutations that produce the same pattern $S$ therefore generate
the same quantum state, so that
\[
\rho_{BE}^{(\pi)}=\rho_{BE}^{(S)}, \qquad S=f(\pi).
\]

The average state received by Eve can thus be written as
\[
\sum_{\pi}P(\pi)\rho_{BE}^{(\pi)}
=
\sum_{S}P(S)\rho_{BE}^{(S)},
\]
where
\[
P(S)=\sum_{\pi:f(\pi)=S}P(\pi)
\]
is the probability of the fixed–point pattern $S$.

Therefore, from Eq.~\eqref{Eve's holevo about pi} the Holevo information between the permutation and Eve is

\begin{eqnarray} \label{final holevo}
\chi'(\pi:E)
=
S\!\left(\sum_{\pi}P(\pi)\rho_{BE}^{(\pi)}\right)
-
\sum_{\pi}P(\pi)S(\rho_{BE}^{(\pi)}) \nonumber\\
=
S\!\left(\sum_{S}P(S)\rho_{BE}^{(S)}\right)
-
\sum_{S}P(S)S(\rho_{BE}^{(S)}).
\end{eqnarray}
Here, $S$ denotes the Von neumann entropy. 

Thus, the Holevo information depends only on the fixed–point pattern.
Again, 
\begin{eqnarray*}
S\!\left(\sum_{S}P(S)\rho_{BE}^{(S)}\right)
-
\sum_{S}P(S)S(\rho_{BE}^{(S)}) \leq H(P(S))
\end{eqnarray*} \cite{Nielsen:2012yss}.
Hence, 
\begin{eqnarray} \label{final holevo 1}
\chi'(\pi:E)\le H(P(S)),
\end{eqnarray}

where the Shannon entropy of the fixed–point pattern distribution is given by
\begin{equation*}
H(P(S)) =
-\sum_{r=0}^{n}
\binom{n}{r}
\frac{\mathcal{D}_{n-r}}{n!}
\log\!\left(\frac{\mathcal{D}_{n-r}}{n!}\right),
\end{equation*}
\noindent where $\mathcal{D}_{n-r}$ denotes the number of derangements of $n-r$ elements. 
Here, $\binom{n}{r}$ counts the number of fixed–point patterns with exactly $r$ fixed points, each occurring with probability $\mathcal{D}_{n-r}/n!$. A detailed derivation is provided in Appendix~\ref{Appendix B}.

Eq.~(\ref{final holevo 1}) therefore establishes the maximum information Eve can extract when she applies the optimal cloning attack to every transmitted qudit without being detected. However, as shown in Fig.~\ref{fig:1}, such a strategy induces a large disturbance and is therefore physically detectable. 

\textit{Bounding Eve’s Information under parametrized model:}
To quantify Eve’s information under the parametrized attack model mention in Sec.~\ref{Detection Probability of}, we introduce a classical random variable $T \in \{0,1\}$ indicating whether a given qudit is attacked ($T=1$) or not ($T=0$). By construction, $T$ is independent of the encoded permutation $\pi$.

We utilize the monotonicity of the Holevo bound under conditioning ($\chi(\pi : E) \leq \chi(\pi : ET)$, where $\chi(\pi : ET)$ is the holevo information conditioned on the joint state $ET$) and the chain rule for mutual information. Expanding this yields
\begin{equation*}
\chi(\pi : E) \leq \chi(\pi : ET)=\chi(\pi : T) + \chi(\pi : E \mid T).
\end{equation*}
Because the attack decision $T$ is independent of Alice's encoding $\pi$, $\chi(\pi : T) = 0$. Expanding the conditional term gives
\begin{equation*}
\chi(\pi : E) \leq p \, \chi(\pi : E \mid T=1) + (1-p)\, \chi(\pi : E \mid T=0).
\end{equation*}
Since no information is leaked when no attack is applied, we have $\chi(\pi : E \mid T=0) = 0$, and thus
\begin{equation*}
\chi(\pi : E) \leq p \, \chi(\pi:E\mid T=1)
\end{equation*}
where $\chi(\pi:E \mid T=1)=\chi'(\pi : E) \leq H(P(S))$ (from equation~\ref{final holevo 1}) denotes the maximum information Eve can extract under a full cloning attack.

The resulting bound $\chi(\pi:E)$ quantifies Eve’s information under the attack model and is used in the evaluation of the secret key rate.

\subsection{Secret Key Rate}
\label{sec:secret_key_rate}

The ultimate performance of the protocol is quantified by the asymptotic secret key rate per transmitted block. According to the Devetak--Winter bound \cite{Devetak_2005}, the extractable secure key rate from the accepted rounds satisfies
\begin{equation}\label{eq:key_rate}
K \geq P_{\mathrm{accept}}(p)\,\Big[ I(B\!:\!A) - \chi(\pi\!:\!E) \Big],
\end{equation}
where $P_{\mathrm{accept}}(p)$ denotes the yield (fraction of blocks passing the subset verification), $I(B\!:\!A)$ is the mutual information between Alice and Bob conditioned on acceptance, and $\chi(\pi\!:\!E)$ upper bounds Eve’s accessible information.

In the proposed scheme, Bob encodes information by selecting a permutation $\pi \in S_n$ uniformly at random, corresponding to an information content of $\log_2(n!)$ bits per block. For accepted rounds, the degradation of correlations is fully characterized by the observable permutation error rate $E_\pi(p)$. Under the assumption of symmetric error distribution over derangements, the mutual information takes the form
\begin{eqnarray}\label{eq:mutual_information}
I(B\!:\!A) = \log_2(n!) + E_\pi(p) \log_2\!\left(\frac{E_\pi(p)}{n!-1}\right) +\nonumber\\ (1-E_\pi(p))\log_2(1-E_\pi(p)).
\end{eqnarray}

As established in Sec.~\ref{Haar}, Eve’s accessible information is constrained by the disturbance she induces, yielding the bound
\begin{equation*}
\chi(\pi\!:\!E) \le p \cdot H(P(S)),
\label{eq:chi_bound}
\end{equation*}
where $p$ is the attack probability and $H(P(S))$ is the entropy of the fixed-point pattern distribution.

\textit{Explicit Parameterized Key Rate.}
To obtain a fully explicit expression, we express all quantities in terms of the physical attack parameter $p$. 

The exact detction probability (Derived in Sec.~\ref{Detection Probability of}) is given by
\begin{equation*}
P_{\mathrm{accept}}(p) = F_p^n + \sum_{k=2}^{n} \binom{n}{k} \mathcal{D}_k F_p^{n-k} \left( \frac{1 - F_p}{d - 1} \right)^k,
\end{equation*}
where the contribution from valid derangements is
\begin{equation*}
\Sigma_{\mathrm{err}}(p) = \sum_{k=2}^{n} \binom{n}{k} \mathcal{D}_k F_p^{n-k} \left( \frac{1 - F_p}{d - 1} \right)^k.
\end{equation*}

Substituting into Eq.~(\ref{eq:key_rate}), the asymptotic key rate admits the explicit lower bound
\begin{align} \label{bounds in key rate}
K(p) &\ge P_{\mathrm{accept}}(p)\,\log_2(n!) \nonumber \\
&\quad + \Sigma_{\mathrm{err}}(p)\,\log_2\!\left(\frac{\Sigma_{\mathrm{err}}(p)}{P_{\mathrm{accept}}(p)(n!-1)}\right) \nonumber \\
&\quad + F_p^n \log_2\!\left(\frac{F_p^n}{P_{\mathrm{accept}}(p)}\right) \nonumber \\
&\quad - P_{\mathrm{accept}}(p)\, \big[p\,H(P(S))\big].
\end{align}

\begin{figure}
    \centering
    \includegraphics[width=1\linewidth]{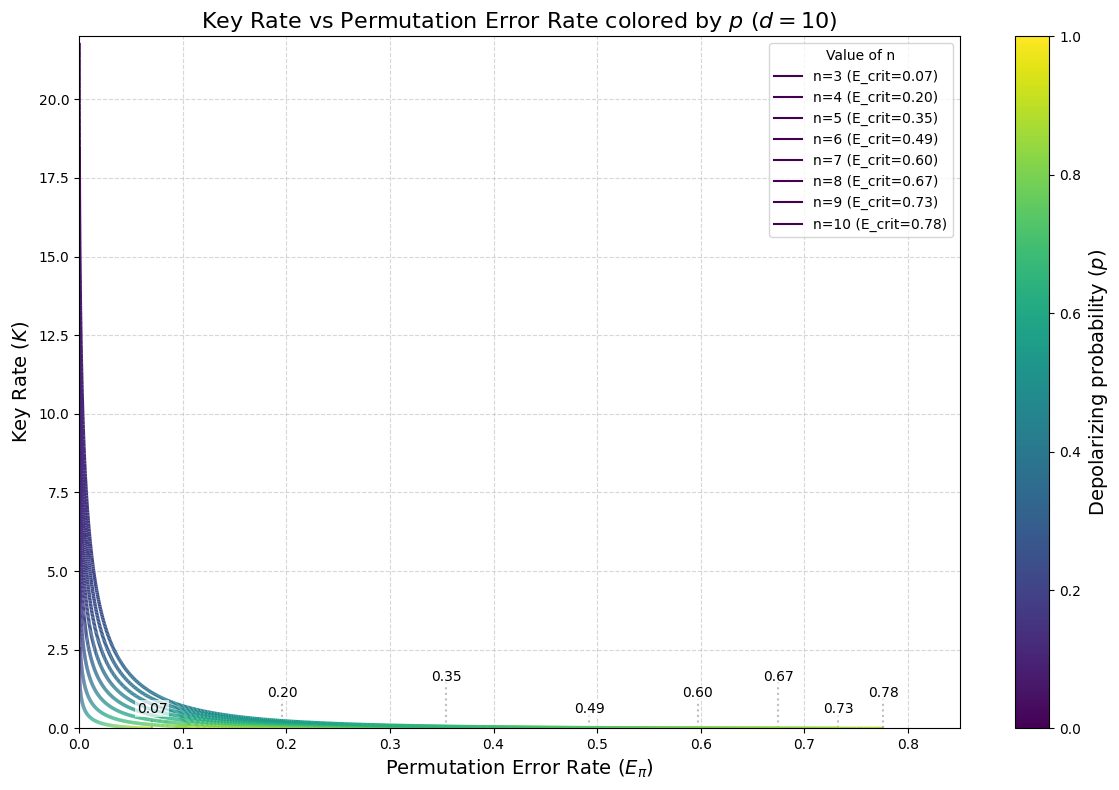}
    \caption{Key rate $K$ as a function of the permutation error rate $E_\pi$ for  $n$ with fixed dimension $d=10$. Each curve is generated parametrically by the depolarizing probability $p$, which is represented by the color gradient. Increasing $p$ drives the system from the low-error, high key-rate regime toward the security boundary. The marked points denote the critical thresholds $E_{\text{crit}}$, where the key rate vanishes ($K=0$). It is observed that $E_{\text{crit}}$ increases with $n$, indicating that larger permutation blocks tolerate higher levels of logical error while maintaining security.}
    \label{fig:3}
\end{figure}

Using Eq.~\eqref{Error_pi} and~\eqref{bounds in key rate}, we plot Fig.~\ref{fig:3}. The key rate versus $E_\pi$ curve captures the fundamental trade-off between information gain and disturbance, with the zero-crossing point defining the security threshold $E_{\mathrm{crit}}$ (the value of $E_\pi$ for which key rate become zero). This figure is central to the protocol, as it determines the admissible noise regime for secure key generation. Below we explicitly discuss about security thresholds. 

\textit{Observable Security threshold and Error based characterization:}
The security of the protocol is fundamentally governed by the observable permutation error rate $E_\pi$, which serves as the effective noise parameter accessible to the legitimate parties. While both the secret key rate $K$ and the error rate $E_\pi$ depend on the underlying attack probability $p$, the latter is not directly observable.

The boundary between secure and insecure operation is formally determined by a critical attack probability $p_{crit}$ satisfying
\begin{equation*}
K(p_{crit}) = 0.
\end{equation*}
However, since $p$ is hidden from Alice and Bob, this condition is operationally expressed in terms of the measurable quantity $E_\pi$. Defining
\begin{equation*}
E_{crit} = E_\pi(p_{crit}),
\end{equation*}
we obtain the observable security threshold.

Thus, instead of working directly with $p$, the protocol is characterized by the relation between the secret key rate and the observable error, $K(E_\pi)$. The key rate versus $E_\pi$ curve (see Fig.~\ref{fig:3}) identifies $E_{crit}$ as the point where the key rate vanishes, thereby separating the regime of secure key generation ($E_\pi < E_{crit}$) from the insecure regime ($E_\pi \geq E_{crit}$).

The dependence of the secret key rate $K$ on the observable permutation error $E_\pi$ is shown in Fig.~\ref{fig:3} for different values of the attack probability $p$. Each curve corresponds to a fixed value of $p$, with $E_\pi$ and $K$ evaluated accordingly. For all cases, the key rate decreases monotonically with increasing $E_\pi$ and vanishes at a critical error threshold $E_{crit}$. This threshold defines the maximum tolerable noise for secure key generation.\\
\textit{Estimation of the permutation error rate:}
The observable error rate $E_\pi$ is estimated via standard parameter estimation. From the set of accepted rounds, Alice and Bob randomly select a subset of size $N_{\text{test}}$. For each selected round, Bob reveals the applied permutation $\pi$, which is compared with Alice’s decoded permutation $\hat{\pi}$. The observed permutation error rate is then given by
\begin{equation*}
E_\pi = \frac{N_{\mathrm{err}}}{N_{\mathrm{test}}},
\end{equation*}
where $N_{\mathrm{err}}$ denotes the number of rounds for which $\hat{\pi} \neq \pi$.

\begin{itemize}
    \item \textbf{Secure Regime ($E_\pi < E_{crit}$):}  
    The observed statistics are consistent with a bounded adversarial influence ($p < p_{crit}$). In this regime, the mutual information advantage is preserved, and a strictly positive secret key ($K > 0$) can be distilled via privacy amplification.

    \item \textbf{Threshold Regime ($E_\pi \approx E_{crit}$):}  
    The system operates at the fundamental security boundary, where $K=0$.

    \item \textbf{Insecure Regime ($E_\pi > E_{crit}$):}  
    The observed error exceeds the certified security region, and the protocol is deterministically aborted to maintain unconditional security.
\end{itemize}

It is to be noted that, although both $E_{crit}$ and the zero-noise key rate $\log_2(n!)$ increase with block size $n$, the corresponding probability of critical attack $p_{crit}$ does not increase monotonically, indicating a trade-off between information gain and induced disturbance. We provide an example for $d=10$ and the corresponding numerical values are summarized in Table~\ref{tab:critical_params}.

\begin{table}[t]
\centering
\caption{Critical parameters for dimension $d=10$ across block sizes.}
\scriptsize
\begin{tabular}{|c| c| c| c|}
\hline
$n$ & $p_{crit}$ & $E_{crit}$ & $\log_2(n!)$ \\
\hline
3  & 0.9123 & 0.0704 & 2.585 \\
4  & 0.9738 & 0.1963 & 4.585 \\
5  & 0.9931 & 0.3544 & 6.907 \\
6  & 0.9851 & 0.4924 & 9.492 \\
7  & 0.9638 & 0.5973 & 12.299 \\
8  & 0.9366 & 0.6748 & 15.299 \\
9  & 0.9071 & 0.7325 & 18.469 \\
10 & 0.8770 & 0.7762 & 21.791 \\
\hline
\end{tabular}
\label{tab:critical_params}
\end{table}

Indeed, in a low-disturbance channel, the protocol benefits significantly from larger block sizes, as they enable substantially higher key rates without compromising security. For example, from Table~\ref{tab:critical_params}, we can say increasing the block size from $n=3$ to $n=10$ raises the zero-noise capacity $\log_2(n!)$ from $2.585$ to $21.791$, while the corresponding $E_{crit}$ also increases from $0.0704$ to $0.7762$. This demonstrates that, under low-noise conditions, the protocol efficiently exploits higher-dimensional encoding to maximize information throughput.

In contrast, in a high-disturbance channel, the protocol exhibits strong noise tolerance due to the increase of the observable threshold $E_{crit}$ with $n$. This allows larger blocks to maintain higher levels of observable error before security is compromised. At the same time, the non-monotonic behavior of $p_{crit}$ provides a natural operating point at intermediate block sizes. Specifically from Table~\ref{tab:critical_params}, we observe, $p_{crit}$ increases from $0.9123$ at $n=3$ to a maximum of $0.9931$ at $n=5$, before decreasing to $0.8770$ at $n=10$. This indicates that the protocol achieves optimal robustness against physical disturbance at moderate values of $n$, while still benefiting from increased key rates.

Overall, this behavior highlights a key advantage of the protocol viz. it offers a flexible operating paradigm in which large block sizes maximize key generation in low-noise settings, while intermediate block sizes provide enhanced robustness in noisier environments.

The results highlight several key advantages of the proposed scheme. First, the use of permutation encoding enables a rapid growth of the key rate with block size, scaling as $\log_2(n!)$, which significantly exceeds standard qudit-based schemes. Secondly, the subset verification mechanism efficiently filters invalid states which ensures that most adversarial disturbances are detected at an early stage. Further, the security is fully characterized by the observable parameter $E_\pi$, eliminating dependence on unobservable attack parameters and enabling a direct operational interpretation. Finally, the flexibility in choosing the block size $n$ allows the protocol to be adapted to different noise regimes, providing an adaptable balance between key rate and robustness.

\section{Conclusion}\label{Conclusion}

In this work, we have introduced and analyzed a two-way permutation-based quantum key distribution protocol that encodes secret information via permutation which is embedded in the ordering structure of $n$-qudit systems drawn from a subset of distinct-tuples. The protocol generates a deterministic key of $\log_2(n!)$ bits per round without basis sifting, representing a significant improvement in raw key rate over conventional approaches. The distinct-tuple constraint unifies key generation and eavesdropping detection within a single projective measurement, which eliminates the need for alternating message and control modes. Our protocol also prevents quantum man-in-the-middle attack~\cite{Pavicic2021} using delayed unitary disclosure mechanism.

We have provided explicit qudit quantum circuit constructions for all operations required by the protocol, namely state preparation and random unitary generation. State preparation by Alice is realized via single-qudit $X$-gates acting on the vacuum state $|00\cdots 0\rangle$, while Bob's permutation encoding is implemented through a sequence of qudit SWAP gates constructed from $\mathrm{CX}_d$ gates. The hidden unitary operations $V_r$ and $Q_r$ are implemented via a decomposition of arbitrary $\mathrm{SU}(d)$ elements into qudit rotation gates $R_{X(p,q)}$, $R_{Y(p,q)}$, and $R_{Z(p,q)}$, using a qudit analogue of the Z-Y-Z decomposition. This provides a complete and physically realizable gate-level description of the protocol within the qudit circuit model.

The security analysis shows that Eve's lack of knowledge of the random basis results in negligible information gain, despite having access to both forward and backward states. This prevents any extraction of permutation information from individual subsystems by eavesdropper. We calculated the Holevo bound on Eve's accessible information explicitly in terms of the fixed-point pattern distribution of the permutation, yielding
\[
\chi(\pi : E) \leq p \cdot H(P(S)).
\]
Subsequently, we have characterized the secret key rate in terms of the observable permutation error rate $E_\pi$ using the Devetak--Winter bound~\cite{Devetak_2005}. We have also identified a critical threshold $E_{\mathrm{crit}}$ below which secure key distillation is guaranteed.

Numerical results demonstrate that the protocol offers a flexible operating regime. Larger block sizes maximize key throughput under low-noise conditions, with the zero-noise capacity scaling as $\log_2(n!)$, while intermediate block sizes provide enhanced robustness in higher-noise environments due to the non-monotonic behavior of the critical attack probability $p_{\mathrm{crit}}$. The detection probability approaches unity for moderate to large values of $d$ and $n$, confirming that the block structure significantly amplifies the visibility of any eavesdropping attempt. Together, these properties establish a direct and operationally transparent link between physical disturbance, statistical detection, and information-theoretic security.

We conclude by noting that the proposed protocol involves two-way quantum communication, achieves a key capacity of $\log_2(n!)$ per block, and assumes trusted state preparation and measurement devices. Extending the protocol to reduce communication overhead, and improve key capacity are promising directions that we leave for future work.

Further, in future, we also plan to extend the analysis to higher-order cloning attacks and coherent collective strategies beyond the symmetric universal cloning model, which require formal treatment. A detailed investigation of the experimental feasibility of qudit state preparation, permutation circuit implementation, and hidden unitary realization in photonic or trapped-ion platforms is a natural next step toward physical realization and warrants further investigation. Finally, the connection between the permutation keys generated by this protocol and the Quantum Permutation Pad~\cite{Kuang_2020} suggests broader applications of this framework as a unified key generation mechanism for both quantum and classical cryptographic systems.

\noindent\textbf{Acknowledgments:} Ms Neha Bag would like to thank the Council of Scientific and Industrial Research (CSIR), India for her research, which is documented in the file no. 08/0155(22631)/2025-EMR-I. Dr. Rohit Sarma Sarkar acknowledges support from Marie Skłodowska-Curie Actions(MSCA)-Ramon Llull AIRA (HORIZON-MSCA-2022-cofund-01, Number: 101126667). Prof. Avishek Adhikari receives partial support from the DST-FIST Project, funded by the Government of India, under Sanction Order SR/FST/MS-I/2019/41.

\bibliography{name}

\appendix

\begin{widetext}
\section{Haar Averaging Derivation} \label{Appendix A}
In this appendix, we derive a simplified form of Eq.~\eqref{Average Term}, which is used in the Sec.~\ref{Haar} of the main text. \\
We consider each individual term of Eq.~\eqref{Average Term}. 

As we know from Eq.~\ref{haar twirl, n=1}, The single-system Haar average is
\begin{equation*}
\mathcal{T}_1=\int V_r |i\rangle\langle i| V_r^\dagger d\mu(V_r)
=
\frac{I}{d}.
\end{equation*}

For two systems from Eq.~\ref{haar twirl,n=2}
\begin{equation*}
\mathcal{T}_2=\int V_r^{\otimes2} X (V_r^\dagger)^{\otimes2} d\mu(V_r)
=
\alpha P_{\mathrm{sym}}+\beta P_{\mathrm{asym}},
\end{equation*}
where
\begin{equation*}
\mathrm{Tr}(P_{\mathrm{sym}})=\frac{d(d+1)}{2}, \qquad
\mathrm{Tr}(P_{\mathrm{asym}})=\frac{d(d-1)}{2}.
\end{equation*}

For distinct indices $i\neq j$ we have
\begin{equation*}
\int V_r^{\otimes2}|ij\rangle\langle ij|(V_r^\dagger)^{\otimes2} d\mu(V_r)
=
\frac{1}{d(d+1)}P_{\mathrm{sym}}
+
\frac{1}{d(d-1)}P_{\mathrm{asym}}.
\end{equation*}

For identical indices
\begin{equation*}
\int V_r^{\otimes2}|ii\rangle\langle ii|(V_r^\dagger)^{\otimes2} d\mu(V_r)
=
\frac{P_{\mathrm{sym}}}{\mathrm{Tr}(P_{\mathrm{sym}})}
=
\frac{2}{d(d+1)}P_{\mathrm{sym}}.
\end{equation*}

\subsection*{Case 1: Fixed point ($\pi^{-1}(k)=k$)}

In this case the first term contains $|i_k i_k\rangle$.

The averaged first term becomes
\begin{equation*}
2 \times \frac{2}{d(d+1)} P_{\mathrm{sym}}
=
\frac{4}{d(d+1)} P_{\mathrm{sym}}.
\end{equation*}

The remaining two terms give
\begin{equation*}
\frac{I}{d}\otimes I + I\otimes \frac{I}{d}
=
\frac{2}{d}I
=
\frac{2}{d}(P_{\mathrm{sym}}+P_{\mathrm{asym}}).
\end{equation*}

Combining all terms of Eq. \ref{Average Term}
\begin{align*}
\bar{\rho}_{BE}^{\mathrm{fix}}
&=
\frac{1}{2(d+1)}
\Big[
\frac{4}{d(d+1)}P_{\mathrm{sym}}
+
\frac{2}{d}(P_{\mathrm{sym}}+P_{\mathrm{asym}})
\Big] \\
&=
\frac{1}{2(d+1)}
\Big[
\left(
\frac{4}{d(d+1)}+\frac{2}{d}
\right)P_{\mathrm{sym}}
+
\frac{2}{d}P_{\mathrm{asym}}
\Big].
\end{align*}

Simplifying,
\begin{equation}
\boxed{
\bar{\rho}_{BE}^{\mathrm{fix}}
=
\frac{d+3}{d(d+1)^2}P_{\mathrm{sym}}
+
\frac{1}{d(d+1)}P_{\mathrm{asym}}
}
\end{equation}

\subsection*{Case 2: Moving point ($\pi^{-1}(k)\neq k$)}

For distinct indices the averaged first term is
\begin{equation*}
2
\left(
\frac{1}{d(d+1)}P_{\mathrm{sym}}
+
\frac{1}{d(d-1)}P_{\mathrm{asym}}
\right).
\end{equation*}

The remaining terms again contribute
\begin{equation*}
\frac{2}{d}(P_{\mathrm{sym}}+P_{\mathrm{asym}}).
\end{equation*}

Thus combine all terms in Eq. \ref{Average Term}
\begin{align*}
\bar{\rho}_{BE}^{\mathrm{mov}}
&=
\frac{1}{2(d+1)}
\Big[
2\left(
\frac{1}{d(d+1)}P_{\mathrm{sym}}
+
\frac{1}{d(d-1)}P_{\mathrm{asym}}
\right)
+
\frac{2}{d}(P_{\mathrm{sym}}+P_{\mathrm{asym}})
\Big] \\
&=
\frac{1}{d+1}
\Big[
\left(
\frac{1}{d(d+1)}+\frac{1}{d}
\right)P_{\mathrm{sym}}
+
\left(
\frac{1}{d(d-1)}+\frac{1}{d}
\right)P_{\mathrm{asym}}
\Big].
\end{align*}

Evaluating the coefficients,
\begin{equation}
\boxed{
\bar{\rho}_{BE}^{\mathrm{mov}}
=
\frac{d+2}{d(d+1)^2}P_{\mathrm{sym}}
+
\frac{1}{(d+1)(d-1)}P_{\mathrm{asym}}
}
\end{equation}

\subsection*{Normalization}

Using
\begin{equation*}
\mathrm{Tr}(P_{\mathrm{sym}})=\frac{d(d+1)}{2},\qquad
\mathrm{Tr}(P_{\mathrm{asym}})=\frac{d(d-1)}{2},
\end{equation*}
one verifies that
\begin{equation*}
\mathrm{Tr}(\bar{\rho}_{BE}^{\mathrm{fix}})=1,
\qquad
\mathrm{Tr}(\bar{\rho}_{BE}^{\mathrm{mov}})=1.
\end{equation*}

\section{Entropy of fixed point pattern}\label{Appendix B}

In this appendix, we rigorously derive the bounds on Eve’s accessible information and justify the approximations used in the Sec.~\ref{Haar} of main text.

As from Sec.~\ref{Haar},we observe $S$ records which positions are fixed points,
Let
\[
r=\sum_{k=1}^n S_k
\]
denote the number of fixed points in a pattern $S$.

For a pattern with $r$ fixed points, those $r$ positions remain
unchanged while the remaining $n-r$ elements must not be fixed.
Therefore the permutation on these $n-r$ elements must be a derangement.

The number of derangements of $m$ elements is
\[
\mathcal{D}_m
\]

Hence the number of permutations that produce the pattern $s$ is
\[
\mathcal{D}_{n-r}.
\]

Since permutations are chosen uniformly,
\[
P(S=s)=\frac{\mathcal{D}_{n-r}}{n!}.
\]

There are
\[
\binom{n}{r}
\]
patterns with exactly $r$ fixed points.

Let
\[
R=\sum_{k=1}^{n}S_k
\]
be the number of fixed points. The distribution of $R$ is therefore
\[
P(R=r)
=
\binom{n}{r}\frac{\mathcal{D}_{n-r}}{n!}.
\]

The Shannon entropy of the fixed-point pattern is
\[
H(P(S))
=
-\sum_s P(S=s)\log P(S=s).
\]

Grouping together all patterns with the same number of fixed points
gives
\[
H(P(S))
=
-\sum_{r=0}^{n}
\binom{n}{r}
\frac{\mathcal{D}_{n-r}}{n!}
\log\!\left(\frac{\mathcal{D}_{n-r}}{n!}\right).
\]

Thus the entropy of the fixed-point pattern distribution is
\begin{eqnarray} \label{Shannon entropy calculation}
\boxed{
H(P(S))
=
-\sum_{r=0}^{n}
\binom{n}{r}
\frac{\mathcal{D}_{n-r}}{n!}
\log\!\left(\frac{\mathcal{D}_{n-r}}{n!}\right)
}.
\end{eqnarray}

\end{widetext}

\end{document}